# Recurrent facial movements and interpersonal coordination in natural conversation

**Furkan Bekmezci**

Independent Researcher, Istanbul, Türkiye

Correspondence: furkanbekmezciistanbul@gmail.com

ORCID: https://orcid.org/0009-0008-7860-0395

## Abstract

Facial movements contribute to conversation, but their recurring forms and relation to other participants' behaviour remain difficult to describe without predefined categories. This study analysed 134.5 hours of English and Dutch dyadic conversation. A self-supervised temporal encoder learned representations of 86,477 facial motion events from facial geometry alone. Clustering identified 27 groups in the full sample and 24 retained listener units, covering 21% and 33% of their respective events. The full inventory was stable under participant resampling; listener membership was less stable. English and Dutch prototypes were similar within a shared clustering, although transfer to a frozen English listener inventory supported only a limited cross-linguistic comparison. In a block-balanced analysis, turn position accounted for 2.9% of the entropy of transcript-derived verbal categories beyond unit identity. The additional contribution of unit identity beyond position was 0.13% and did not reach significance. Discrete units also provided a small timing benefit in previously unseen conversations. Applying the same architecture to manual movement did not produce a comparable inventory. Treated as timed events, however, partner hand movements aligned more closely with listener facial events than the listener's own hand movements did. After matching gesture onsets on speech state, the difference in observed-to-expected ratios was 0.18, with a 95% interval of 0.10–0.27. This difference recurred in a separate sample without refitting. The findings describe recurrent facial forms whose occurrence depends on the wider conversational setting.

# 1 Introduction

Listeners blink, lower their gaze, raise their eyebrows and move their heads as a conversation unfolds. Speakers also use the face while holding the floor, searching for words or responding to what has just been said. Many of these movements have been described as conversational facial gestures rather than as expressions of a discrete emotion (Bavelas & Chovil, 2000, 2018; Chovil, 1991). Corpus studies have examined, for example, facial signals accompanying questions and social actions, and listener blinks near the ends of speakers' turns (Hömke et al., 2017, 2018; Nota et al., 2021, 2023). These studies usually begin with categories defined by a researcher and then measure their occurrence and timing.

The present study begins with movement. It asks whether recurring temporal patterns can be recovered from facial geometry without semantic labels, and then examines where those patterns occur in conversation. This separates the definition of a movement from the interpretation subsequently assigned to it. The approach addresses concerns about using verbal labels both to define and to validate facial expression categories (Adams & Weisbuch, 2026; Barrett et al., 2019).

Three questions guide the analysis. First, does an inventory learned from facial motion remain recognisable across participants, resampled datasets and measurement systems? Second, how are its units related to turn position, verbal context and subsequent speech? Third, are listener facial events coordinated with hand movements produced by the listener or by the partner? The last question extends the analysis beyond the person producing the facial movement. It is tested on the same conversations, but does not follow logically from the results for verbal context.

The study concerns the production and interpretation of visible behaviour. Following the distinction drawn by Dawel et al. (2026), the corpus analyses examine production, and the observer pilot examines agreement in interpretations. Neither measures how accurately observers infer a participant's internal state, because no independent measure of that state is available. Throughout the paper, a *unit* denotes a recurring movement pattern. Terms such as *nod* describe its shape and do not assign it a communicative function.

# 2 Previous research

Conversational uses of the face have a long descriptive history. Ekman (1979) distinguished conversational brow movements from emotional signals, and Chovil (1991) documented facial displays associated with the structure and content of dialogue. Bavelas and Chovil (2000, 2018) placed these displays within an account of visible actions integrated with speech. Gaze and head movement also contribute to turn organisation (Duncan, 1972; Kendon, 1967). More recent work has quantified associations between particular facial signals and social actions (Nota et al., 2021, 2023), as well as the timing and perceived communicative role of listener blinks (Hömke et al., 2017, 2018).

Several computational approaches have sought units directly in movement data. Aligned cluster analysis groups facial trajectories (Zhou et al., 2010), and temporal commonality discovery identifies recurring events in paired sequences (Chu et al., 2012). Image-based expression dictionaries and temporal facial substates offer related ways to describe facial variation (Cuve et al., 2026; Sariyanidi et al., 2025; Tran et al., 2025). Computational studies have also learned representations of conversational gesture (Ghaleb et al., 2024; Ginosar et al., 2019). The present work combines movement discovery with tests of conversational distribution, transfer and coordination across channels.

Identity is a difficulty for this approach. An embedding intended to represent expression can retain information about the person producing it. Chapariniya et al. (2025), for example, reported 61% identification accuracy in a 1,429-person task using conversational expression dynamics. The current analyses therefore measure identity information and use participant-aware evaluation rather than assuming that geometric features remove it.

Turn-taking research provides a second point of comparison. Prosody, pauses and linguistic context predict turn transitions and feedback (Ekstedt & Skantze, 2022; Gravano & Hirschberg, 2011; Skantze, 2021; Ward & Tsukahara, 2000). Any timing information supplied by facial units should be assessed alongside these established sources.

Interpersonal coordination can also involve different body parts (Koul et al., 2023). Research has related one participant's manual movement to the partner's head movement and gaze (Fauviaux et al., 2024; Haraped et al., 2025), and has associated gestures with faster spoken responses (Holler et al., 2018; ter Bekke et al., 2024). Direct comparisons of own and partner channels have found stronger own-channel coupling for head–wrist movement and gaze (Fauviaux et al., 2024; Hessels et al., 2024). These findings motivate a corresponding comparison for the face, including movements of the eyes and mouth. Özkul et al. (2012) provide earlier work on unsupervised facial and upper-body units within speakers; the present study does not establish equivalence between that method and the within-person analysis used here.

Most listener-response systems reviewed for this study use the speaker's audio, words, gaze, head pose, action units or video features. Onishi et al. (2023, 2025) included both participants' shoulder, elbow and wrist keypoints in voice-activity prediction. Gesture improved turn-shift prediction but reduced vocal backchannel F1 from 0.716 to 0.705 relative to audio alone; Saga and Pelachaud (2025) reported a similar direction. Those results concern vocal events. Whether manual movement helps explain listener facial events remains a separate empirical question.

## 3 Materials

### *3.1 Conversation corpora*

The discovery sample comprised 134.5 hours of participant video from two corpora (Table 1). Seamless Interaction provides unscripted, prompted dyadic conversations recorded in a studio, with a separate camera and lapel microphone for each participant (Agrawal et al., 2025). The naturalistic configuration used here includes 1080p video at 30 frames per second, word-aligned transcripts, voice-activity records and 133-point COCO-WholeBody skeletons. The sample contained 2,244 participant recordings from 1,226 people in 1,125 interactions, totalling 123.0 hours, with at most four recordings per participant. The corpus is distributed under CC BY-NC 4.0.

IFADV contains Dutch face-to-face dialogues between acquainted speakers (van Son et al., 2008). Its 46 participant recordings, from 40 people in 23 conversations, contributed 11.5 hours. Dutch recordings were not used to train the encoder. They were used for the cross-linguistic comparisons described below. IFADV is distributed under GPLv2 or later.

**Table 1**

*Discovery corpora and detected facial events*

| | Seamless Interaction | IFADV | Total |
|---|---|---|---|
| language, country | English, USA | Dutch, Netherlands | |
| recordings (per participant) | 2,244 | 46 | 2,290 |
| participants | 1,226 | 40 | 1,266 |
| conversations | 1,125 | 23 | 1,148 |
| hours of per-participant video | 123.0 | 11.5 | 134.5 |
| motion events | 78,473 | 8,004 | 86,477 |
| events per minute | 10.6 | 11.6 | 10.7 |

### *3.2 Facial measurements and event detection*

A region-tracked MediaPipe FaceLandmarker extracted 478 landmarks, 52 ARKit blendshape coefficients and a rigid head transform at 15 frames per second. Frames without a detected face were interpolated and flagged. Tracking validity was subsequently evaluated for each cluster. The 71 per-frame signals included eye aperture, mouth aperture and width, brow height, gaze proxies, head yaw, pitch and roll with their velocities, motion energy with and without the mouth region, and blendshape coefficients. Signals were robustly z-scored within each recording. A separate representation used SMIRK to estimate FLAME expression, jaw, eyelid and pose coefficients (Retsinas et al., 2024).

Facial events were segmented at peaks in non-mouth motion energy using hysteresis thresholds. The detector returned 86,477 events lasting 0.5–6 seconds, with a median of 1.7 seconds and a rate of 10.7 events per minute. The *apex* is the frame of maximum motion energy. It marks the fastest change in an event, not necessarily its most extreme facial configuration.

Participant and session identity, language, voice activity and transcripts were stored separately from the facial features. The encoder and clustering stages could not access these evaluation variables, a separation enforced by a unit test. Skeleton data were used only by the manual branch of the analysis.

## 4 Methods

### *4.1 Temporal representation*

A four-layer transformer with 0.85 million parameters mapped each facial event to a 128-dimensional embedding. The objective combined contrastive learning between augmented views of the same event, temporal-order discrimination and masked-step reconstruction. Contrastive negatives came from the same recording to reduce the usefulness of participant identity. A chunk-shuffled copy of the event served as a hard negative. Three controls used the same training or evaluation procedure as applicable: an encoder presented with one repeated frame, evaluation with shuffled temporal input, and an encoder with untrained weights.

Head-turn direction partly reflects where a conversational partner sits. Without left–right folding, otherwise similar movements in opposite directions formed separate clusters. A mirrored feature layout, implemented through 48 channel swaps and six sign reversals, was therefore applied to one contrastive view with probability 0.5. The cosine similarity between an event and its mirror increased from 0.65 to 0.96.

### *4.2 Clustering and validation*

Uniform Manifold Approximation and Projection (UMAP) reduced embeddings to ten dimensions using cosine distance and 30 neighbours. Hierarchical Density-Based Spatial Clustering of Applications with Noise (HDBSCAN) then identified clusters with a minimum cluster size of 50 and minimum samples of 10. These settings were selected in a stability sweep. Stability was assessed by refitting the reduction and clustering after retaining 80% of participants, then comparing labels on events shared by the resamples. Adjusted Rand indices (ARIs) were calculated both on jointly clustered events and with the unassigned category included.

Covariance-matched Gaussian embeddings were passed through the same pipeline in 20 surrogate runs, varying both the draw and the reduction seed. This comparison tests whether the observed clustering exceeds that produced by this particular covariance-matched reference. Identity information was assessed with a linear participant-identity probe and the same-person share among each event's ten nearest neighbours.

### *4.3 Conversational role*

Joint clustering was strongly influenced by whether the person was speaking. Events were therefore also separated using the person's voiced-frame share. Listener events had a share of at most 20%, and speaker events at least 80%. The intermediate 35% of events were excluded from role-specific clustering. Voice activity determined these subsets but was not an input to the encoder. The listener threshold allows some voicing within an event and should not be read as a requirement for complete silence.

### *4.4 Unit prototypes*

Each unit was summarised by a median trajectory from up to 150 events selected to represent different participants. Prototypes covered one second before and after the apex and included the 52 blendshape coefficients and changes in head pose. The accompanying catalogue records event count, participant coverage, duration and bootstrap stability. Listener units are prefixed L and full-inventory units M. Supplementary Section S2 describes an approximate mechanical mapping to channels related to the Facial Action Coding System (FACS), and the timing of individual channels.

### *4.5 Comparisons across languages and measurement systems*

English and Dutch events were embedded with the English-trained encoder and clustered together. For units with sufficient observations in both languages, language-specific prototype vectors were compared using Pearson correlations. English split-half correlations provided a sampling reference; correlations with other units' Dutch prototypes assessed specificity. Because cluster membership was shared, this is a test of consistency within the joint inventory.

A separate transfer analysis assigned 1,259 Dutch listener events to the frozen English listener inventory using a ten-nearest-neighbour rule, without clustering the Dutch events. The entire pipeline was also rerun with SMIRK/FLAME coefficients. An exploratory comparison with Turkish data was limited to prototype space because some encoder inputs were unavailable (Supplementary Section S3).

### *4.6 Manual movement*

The manual branch used a 114-channel representation derived from the released skeletons (Figure 1). Wrist and elbow positions were expressed relative to the shoulder midpoint and normalised by shoulder width. Features also included velocity and acceleration, wrist-centred and hand-size-normalised finger coordinates, hand aperture, thumb–index distance, orientation, separation and contact, shoulder rotation, torso lean, and arm and finger motion energy. The 68 facial points and five head points were excluded to avoid measuring facial or head movement in both branches. Legs and feet, generally outside the frame, were also excluded. Ten posture channels were high-pass filtered against a four-second running median to reduce differences in resting hand position.

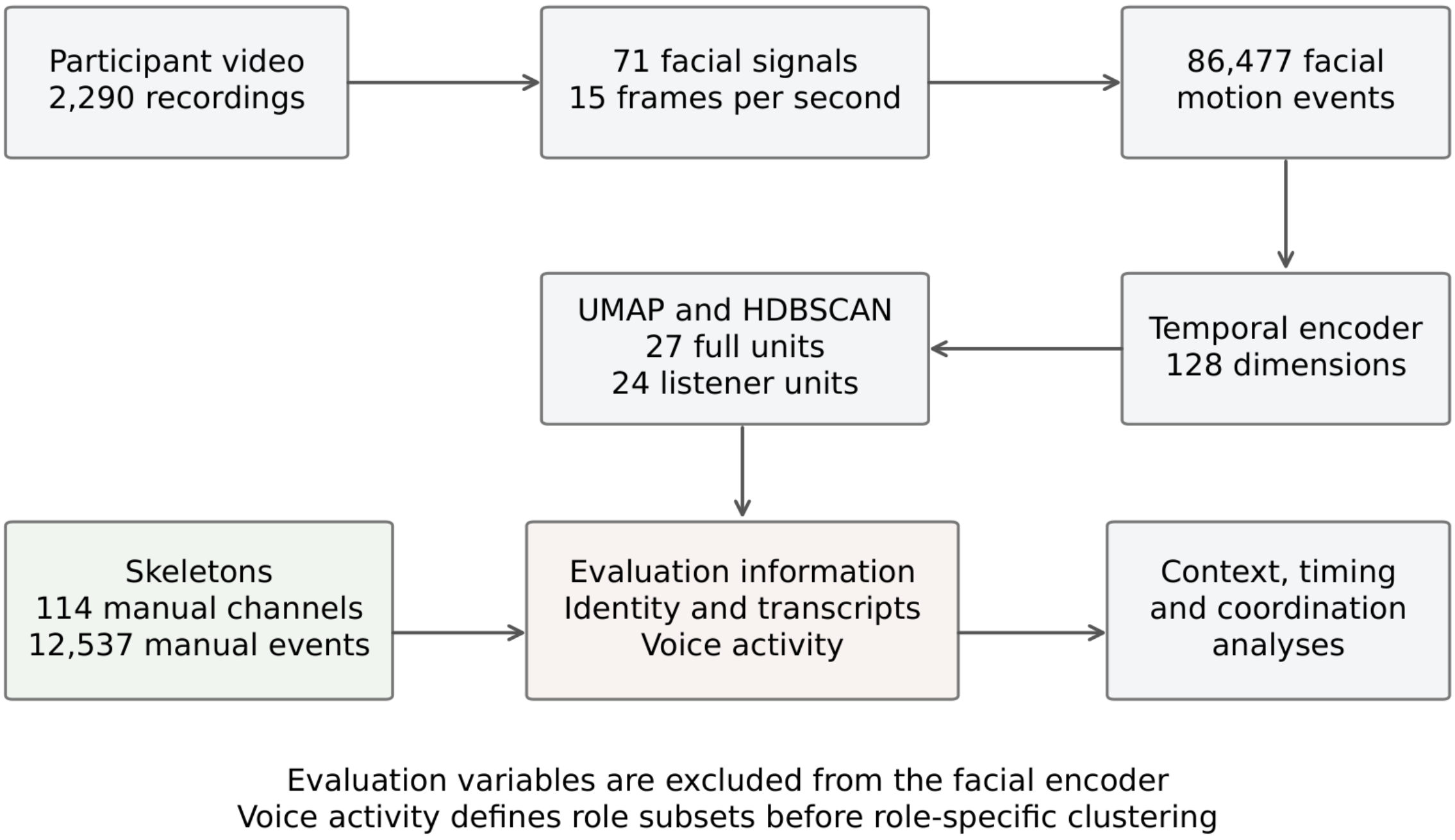

**Fig. 1** Facial and manual processing. Facial geometry supplies the event encoder and clustering. Identity, transcripts and voice activity are excluded from the facial encoder; voice activity is used to define role-specific subsets. The manual branch supplies timed events for coordination analysis

The same peak-based segmenter was applied to arm motion energy, with thresholds selected in a sweep examining event merging. To reduce detections of small resting movements, an event was retained only if a wrist rose at least half a shoulder width above its own four-second running-median resting level. This retained 12,537 of 40,949 candidates. The encoder architecture, objectives, clustering and surrogate comparison followed the facial analysis.

### *4.7 Verbal context and turn position*

For each clustered event, the apex was aligned with both participants' word timings. The previous, current and next turns were presented to a locally run language model, together with a three-second excerpt on each side of the apex. Gemma 4 31B instruct generated four brief descriptions without access to video. The same model grouped 8,971 distinct descriptions of the person's likely activity into 27 verbal-context categories. Analyses were repeated with 32 and 57 categories. Reliability checks used a paraphrased prompt and TypeSafe Jev, a decision-only model (Supplementary Section S4). These labels provide a noisy transcript-based description of context; they do not define the facial units or establish a participant's intentions.

Each event was assigned the partner's voice state at its apex: speaking, silent for less than one second, or silent for at least one second. A preceding-question indicator was also recorded. Random moments from the same recordings supplied base rates, and each unit's position profile comprised its log enrichments over those rates. Across the 276 pairs of listener units, prototype similarity was compared with position-profile similarity using a Mantel test with 20,000 permutations. The analysis was repeated for individual facial regions.

Conditional mutual information tested the association between unit identity and verbal category after accounting for turn position, and the association between position and category after accounting for identity. Position comprised nine strata, formed by crossing voice state with within-state terciles of elapsed time since the partner's speech onset. Because empirical mutual information is upwardly biased in sparse tables, results are reported as excess over a permutation null, divided by category entropy.

Dependence was handled through connected components of a graph linking participants who shared a session. The relevant sample contained 923 participants in 736 sessions, forming 506 blocks. Each draw retained at most one event per block, and the statistic averaged 100 such draws. Each of 10,000 null replicates repeated this complete averaging procedure. Reported $p$ values use $(k + 1)/(B + 1)$, where $k$ counts null statistics at least as large as observed and $B$ is the number of replicates. Blocks were not bootstrapped for this information analysis, because duplicating observations alters the estimator's sparse-table bias.

### *4.8 Voice context and speech timing*

Voice descriptors included each participant's voiced-frame share within 0.5 seconds of the apex, and Praat pitch and intensity relative to the recording median. A recurrent prosody encoder was separately trained to retrieve voice windows from frozen facial embeddings using a contrastive objective. Its evaluation is reported in Supplementary Section S5.

Consecutive clustered events from the same person formed a bigram if they were less than five seconds apart. Counts were compared with within-recording permutations. For speech timing, gradient boosting predicted events within two seconds after the end of a facial event from the current turn state. Five-fold cross-validation grouped participants by connected conversational components. Gains from adding unit identity, continuous embeddings or event kinematics were measured in held-out log-likelihood and expressed as a proportion of outcome entropy. Unit labels were permuted within turn-state and pause-duration strata for the null comparison. Because a centred filter contributes to event-end detection, the timing analysis was repeated with an anchor 0.6 seconds later. Additional models included the partner's preceding words and both participants' prosody.

### *4.9 Alignment of facial and manual events*

Alignment was measured separately between listener facial events and their own hand movements, and between the same facial events and the partner's hand movements. Two counting rules served different analyses. A facial–manual pairing counted every pair of overlapping intervals, so one facial event could contribute several pairings. The main speech-matched and between-sample comparisons instead counted a facial event once if it overlapped at least one manual event. Per-unit maps and apex-order analyses used pairings.

The first null circularly shifted all gestures in a recording by one random offset over that recording's full duration. This preserved gesture counts, durations, spacing and total coverage while disrupting their alignment with facial events. An interval crossing the recording boundary was treated as the union of its end and start portions. Ratios divide observed counts by the mean over 2,000 null replicates; the smallest attainable p value is approximately .0005.

A second null matched each gesture onset to the gesturer's speech state. Voice activity was coded at 0.1-second resolution as voiced, silent for less than one second, or silent for at least one second. Events retained their durations and were placed longest first. For each event, up to 40 candidate onsets were drawn uniformly from frames with its original speech state. The first candidate without overlap with an already placed event was accepted; if all candidates overlapped, the last was retained. This rejection step limited the loss of temporal coverage caused by overlapping random placements. A diagnostic over 500 recordings and 20 draws per recording found that mean coverage differed from observed coverage by less than 0.01%; 0.01% of placements exhausted all candidates. Unlike the circular shift, this procedure does not preserve spacing between successive gestures. Both nulls were therefore retained.

The partner-minus-own count difference was evaluated directly within each null replicate. A separate effect measure was the difference between the two observed-to-expected ratios, with intervals from 5,000 bootstrap resamples of participant blocks. Supplementary Section S6b gives the calculation and coverage diagnostic.

Additional analyses excluded head-dominated facial units, restricted the sample to recordings with frequent gestures, and matched partner gesture onsets on a gaze proxy. This proxy combined standardised head and eye deviation from the person's resting direction, split at the recording median. Partner gaze-toward bouts were also substituted for gestures. Apex order was assessed against its own shifted reference, since unequal event durations and the overlap requirement can produce an apparent temporal lead even without coordination.

### *4.10 Observer pilot*

Eight adult volunteers began a two-stage study using silent clips without transcripts; six completed both stages. Each completer viewed 135 clips and 120 pairs. Raters first wrote a description of each clip, with an option to call it uninterpretable. Repeated clips served as catch trials. They then judged whether two clips had the same or different communicative functions, with an unclear option. Pairs came from the same or different facial units and from a matched random-embedding control. Only completers entered either analysis.

Intervals were bootstrapped over pairs because all raters judged the same stimuli. Agreement was summarised using a two-way random-effects intraclass correlation. Free descriptions were evaluated with two language-model instruments, one comparing pairs of descriptions and one considering all descriptions of a clip together. These scores are model assessments of human-written descriptions, distinct from the raters' direct pair judgements. Recruitment, missing responses and scoring details are given in Supplementary Section S7; the Declarations section provides the consent and ethics information.

### *4.11 AI assistance*

Claude assisted with coding, analysis and initial drafting. OpenAI Codex assisted with English revision, reference checks and document preparation. The author is responsible for the methods, interpretation and final text. These uses are separate from the language-model procedures described in Sections 4.7 and 4.10.

## 5 Results

### *5.1 Recurrent facial patterns*

The full event set produced 27 clusters containing 18,182 events, or 21% of detected events. Cluster sizes ranged from 50 to 3,996, with at least 16 participants in every cluster and 914 in the largest. Participant resampling returned $27 \pm 2$ clusters and an adjusted Rand index of .96 on clustered events. The static and untrained controls each produced three clusters. Shuffling temporal input produced 90 clusters with lower resampling stability, $ARI = .38$. Gaussian surrogates produced 2–8 clusters across 20 runs, with a median of three and a median unassigned share of 74% (Figure 2).

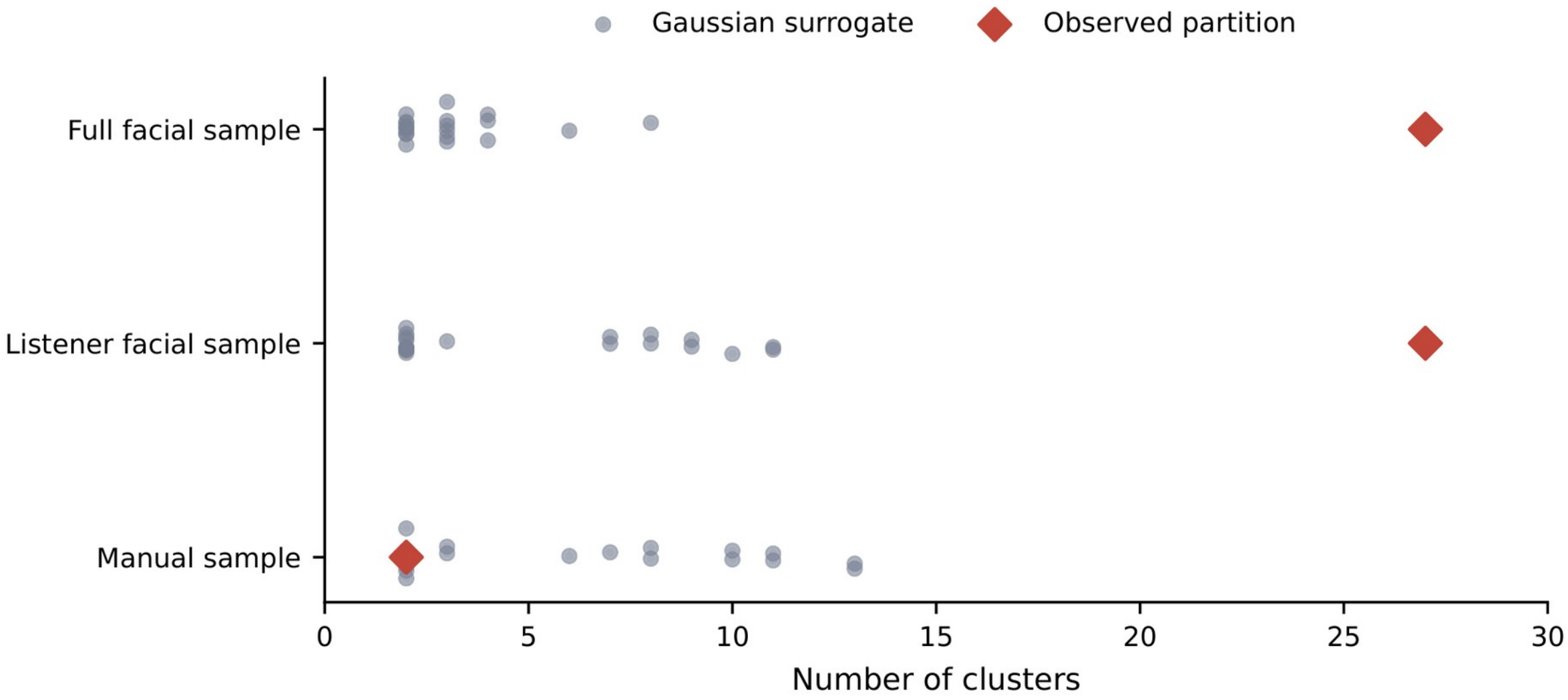

**Fig. 2** Cluster counts for observed data and 20 covariance-matched Gaussian surrogates per representation. Listener counts precede exclusion of three tracking-artifact clusters. Small vertical offsets separate repeated surrogate counts

No participant accounted for more than 11% of any cluster, but identity information remained in the embeddings. The linear identity probe achieved 10.1% accuracy, approximately 50 times chance.

Adversarial training reduced this information only while also weakening the movement structure. The subsequent analyses therefore retained controls for participant dependence.

The role-specific analysis included 30,202 listener events. It initially returned 27 clusters containing 10,360 events, with a silhouette score of .49. Three clusters were excluded because their median tracked-frame shares around the apex were .45, .48 and .58, below the .70 criterion. These clusters largely represented interpolated tracking gaps and contained 377 events. All retained units had a median tracked share of at least .87; 22 of 24 had a share of 1.00. The final listener inventory comprised 9,983 events, or 33% of listener detections.

The listener inventory was less stable than the full inventory. Seven of ten participant resamples returned 19–26 units, with an ARI of .74 on clustered events. Three resamples collapsed to two units under excess-of-mass cluster selection. Including unassigned events reduced the ARI to .34, and the clustered-versus-unassigned decision agreed on 65% of shared events. Listener surrogates returned a median of 2.5 clusters and a maximum of 11. The results support recurring structure relative to this reference, but do not establish a fixed number of listener units or stable membership for every event.

### *5.2 Movement profiles*

The prototypes contain recognisable combinations of eye, brow, mouth and head movement (Figure 3; Table 2). Gaze lowering with a blink is common, including the largest unit, L5, with 3,733 events from 819 participants. L17 combines a stronger blink and gaze lowering. Other units include downward head movement (L24, L26 and L25), head raising (L3, L16, L23 and L12), a turn (L18) and a tilt (L15). Brow movement is prominent in L13 and L14, lower-lip movement in L10 and L0, and lateral gaze shifts in L9 and L11. These families overlap because each prototype contains several channels.

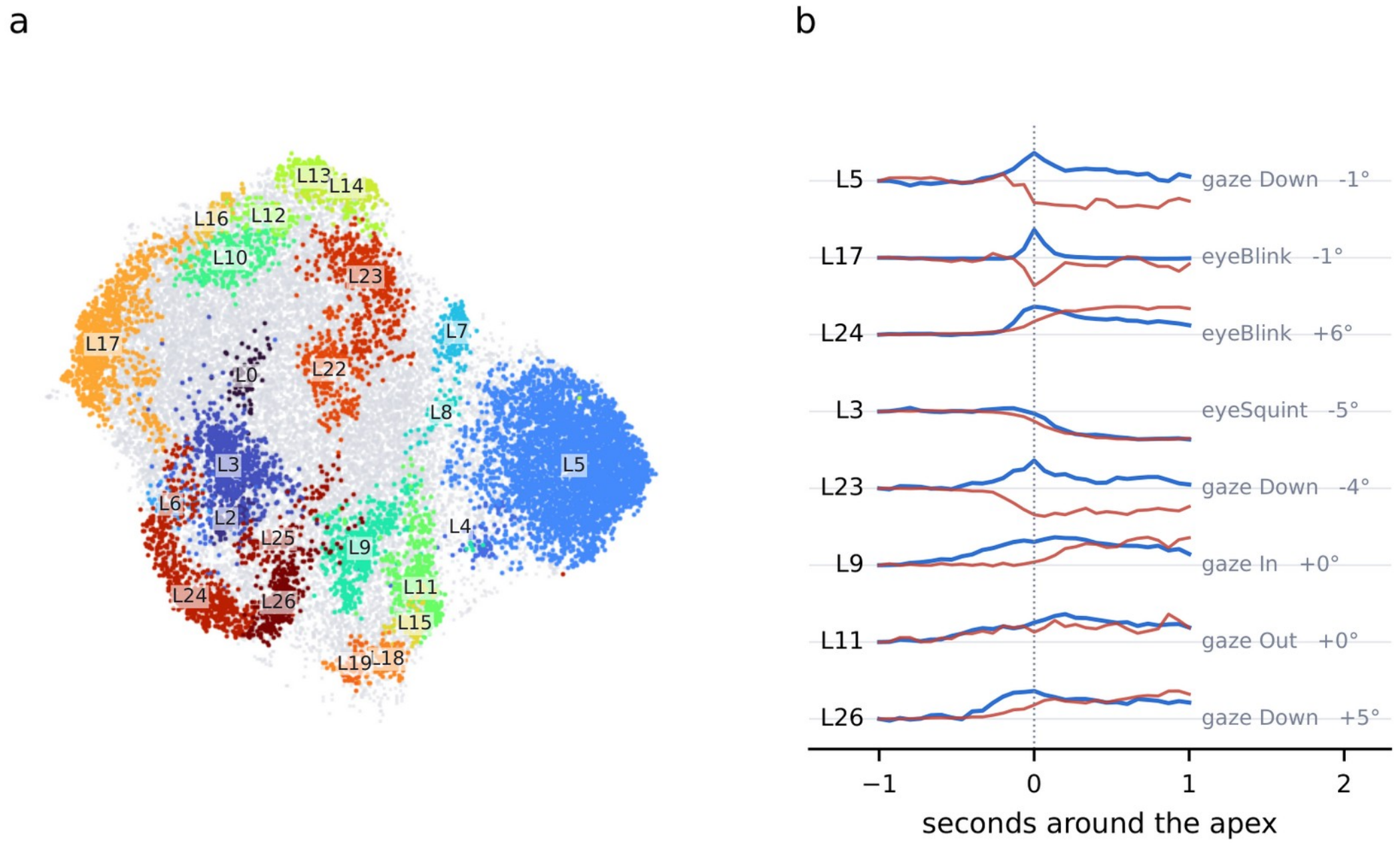

**Fig. 3** Listener inventory. Panel a shows the embedding map with 24 retained units and 9,983 assigned events. Panel b shows the largest-changing blendshape and head-pitch trajectories for the eight largest units. Each trace is scaled to its own maximum absolute displacement, so amplitudes cannot be compared across traces. The blue trace shows the blendshape channel and the red trace shows head pitch. Printed head angles are changes at the apex relative to the initial frame

The full inventory additionally contains speaker-associated patterns. M11 combines laughter with upper-lip raising and contains 3,996 events from 914 participants. M15 includes brow raises observed around points in speech, while M12 and M24 include gaze shifts during word search. These descriptions summarise observed contexts without assigning a unique function to the movements.

The median listener event reached its apex after 0.50 seconds and ended 0.63 seconds later. This asymmetry reflects the detector's different onset and offset thresholds and cannot be interpreted as evidence of a spontaneous-versus-posed movement profile (Cohn & Schmidt, 2004). During the second after the apex, none of the 24 median prototypes returned to within 20% of its peak displacement. At this horizon, the prototypes therefore describe sustained changes in configuration. Individual channels within a unit reached their maxima at different times (Supplementary Section S2).

**Table 2**

*The four largest listener units*

*Panel A. Counts and duration*

| Unit | Events | Participants | Duration (s) | Stability |
| --- | --- | --- | --- | --- |
| L5 | 3,733 | 819 | 1.7 | 0.95 |
| L17 | 966 | 354 | 0.9 | 0.85 |
| L24 | 702 | 390 | 1.1 | 0.58 |
| L3 | 688 | 375 | 1.1 | 0.65 |

*Panel B. Movement and context*

| Unit | Movement profile | Verbal context | Voice context |
|---|---|---|---|
| L5 | gaze down (+0.18), blink (+0.16) | processing new information 16% (16%); active listening 15% (19%) | both voices on and raised |
| L17 | strong blink (+0.47), gaze down (+0.47) | active listening 40% (19%); empathy 10% (5%) | own silent (2%), partner 43% |
| L24 | blink, gaze down; nod down (pitch +6°) | active listening 18%; acknowledging 11% (8%) | both mostly silent |
| L3 | gaze down; head raise (pitch −5°) | processing new information 26% (16%) | own silent, partner 28% |

*Note.* Context percentages refer to categorised events within the unit; parentheses give the overall percentage where available. Voice context is the voiced-frame share within 0.5 seconds of the apex. Stability is the catalogue's bootstrap stability measure. The complete inventory appears in Supplementary Table S2.

### *5.3 Transfer across languages and measurement systems*

Thirteen jointly clustered units had enough English and Dutch events to estimate a prototype in each language. Their mean correlation was .79, compared with .82 between English split halves and .00 between nonmatching English and Dutch prototypes (Figure 4). The matching Dutch prototype was the nearest for 11 units and among the nearest three for all 13. The weakest matches were M11, $r = .50$, whose English split-half correlation was .38, and M9, $r = .49$.

These comparisons show consistency within shared clusters. They do not demonstrate that independently clustering Dutch data would recover the same inventory. In the separate frozen-inventory test, 28% of 1,259 Dutch listener events were assigned to a unit, compared with 34% in English. Unit frequencies correlated at .98 across languages, but 62% of assigned Dutch events belonged to L5, compared with 36% in English. Only four units received at least ten Dutch events. The transfer result is consequently informative for a limited subset of the listener inventory.

Using SMIRK/FLAME coefficients produced 21 listener units. Among the 15% of listener events clustered by both representations, adjusted mutual information was .47 and ARI was .52. For larger MediaPipe units, 70–99% of shared events mapped to a single SMIRK unit. In the mixed-role analysis, same-person nearest neighbours were more common with SMIRK than with the original representation, 14.4% versus 10.9%. Agreement across measurement systems was therefore partial and coexisted with residual identity information.

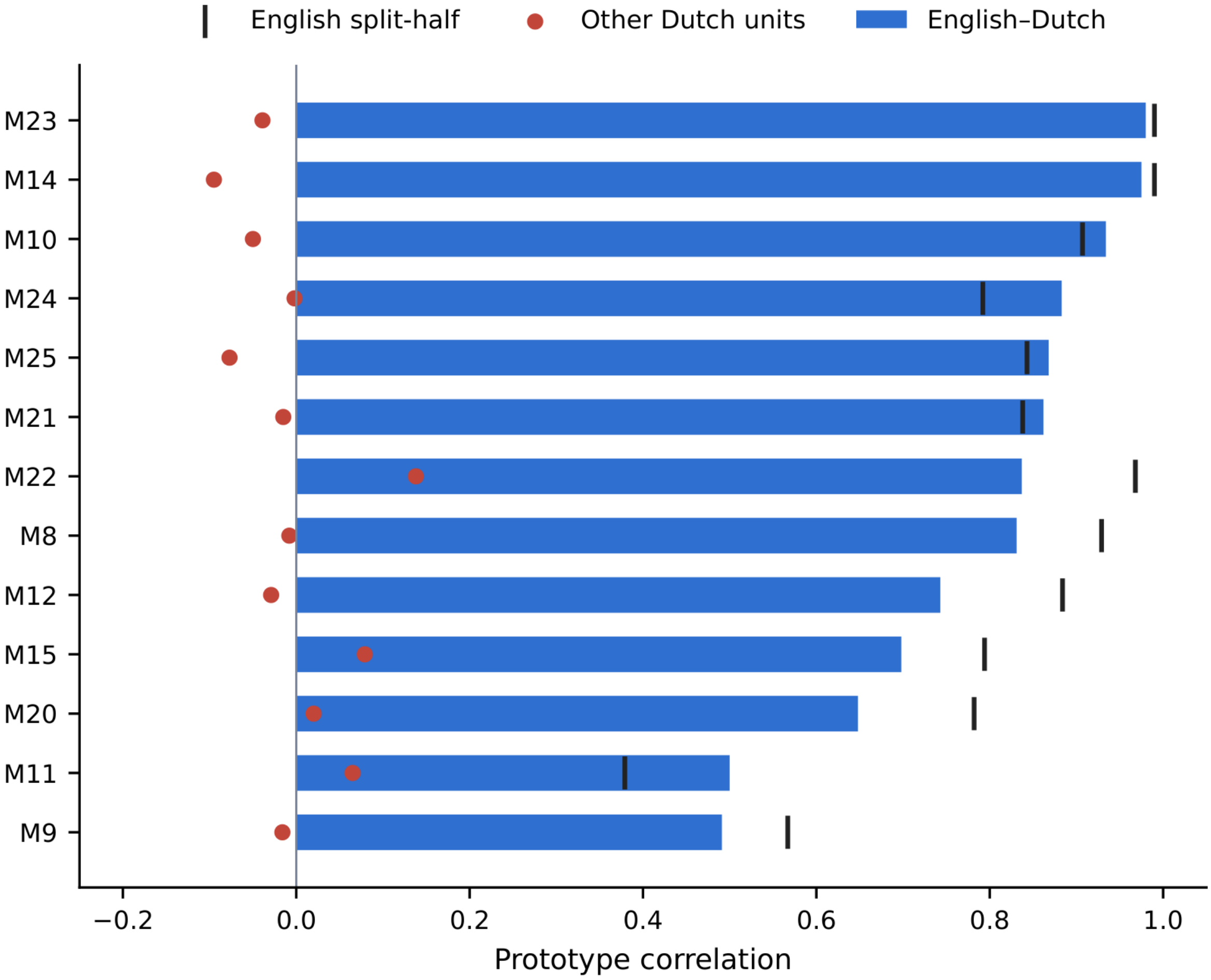

**Fig. 4** English–Dutch prototype correlations for 13 units in the shared full inventory. English split-half correlations provide a sampling reference. Red points give the mean correlation with nonmatching Dutch prototypes

### *5.4 Observer judgements*

The six completers were aged 20–25. They judged same-unit pairs to have the same communicative function on 56% of valid trials, 97/173, with a 95% pair-bootstrap interval of 49–63%. The corresponding rate for different-unit pairs was 24%, 40/167, interval 18–31%. The difference was 32 percentage points, interval 17–46 (Figure 5). All six raters showed the same ordering, with individual differences of 25–43 points. The same-unit rate alone did not differ reliably from 50%; the supported result is the contrast between pair types.

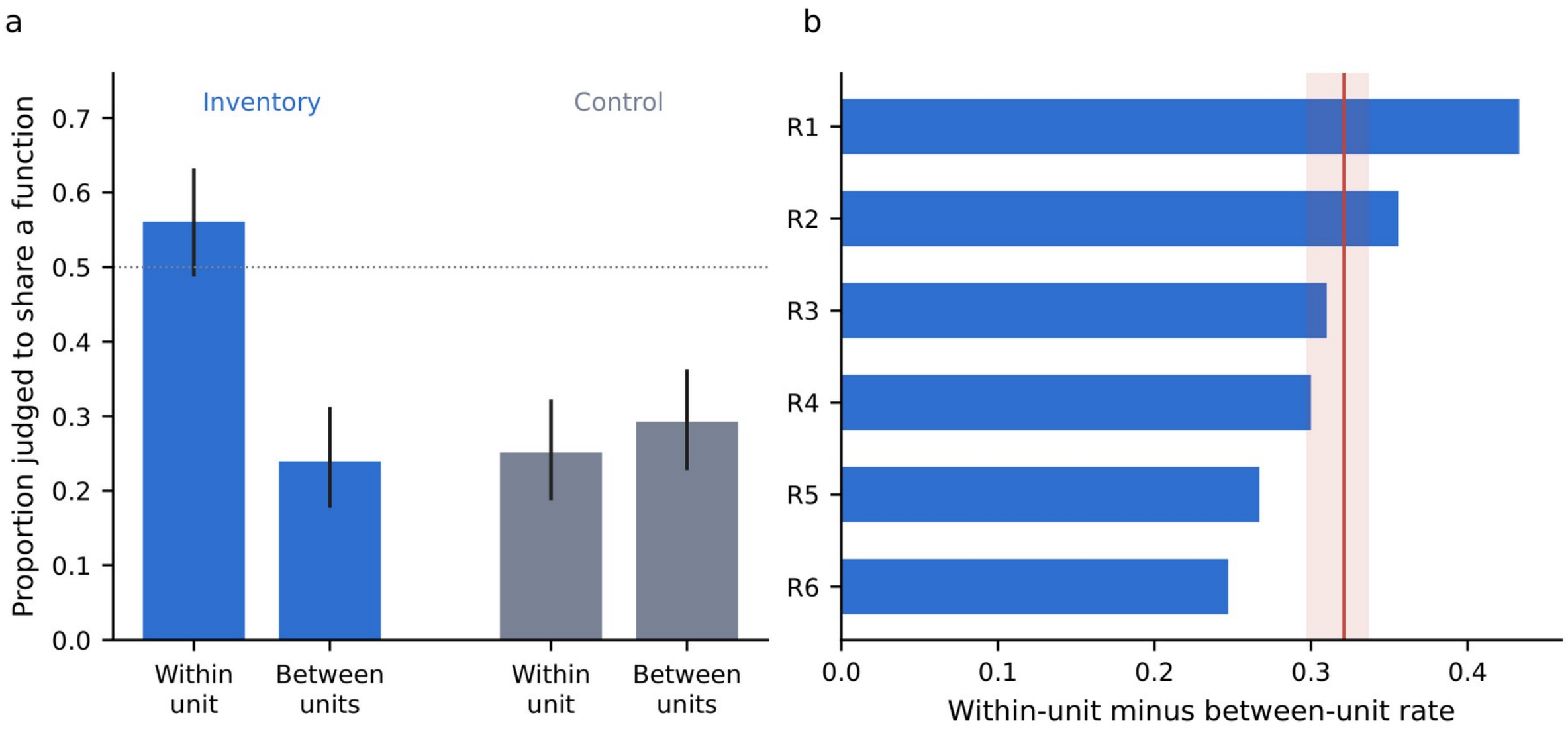

**Fig. 5** Observer pair judgements. Panel a shows the proportion of valid judgements assigning the same communicative function, with 95% intervals bootstrapped over pairs. Panel b shows the within-unit minus between-unit difference for each rater, using the same R1–R6 identifiers as Supplementary Table S11. The vertical line is the pooled inventory difference; shading gives the range obtained by omitting each rater

The random-embedding control showed no corresponding advantage, with rates of 25% for within-cluster and 29% for between-cluster pairs. The direct inventory-by-pair-type interaction was 36 percentage points, interval 17–55, $p = .0009$ under permutation of the inventory label.

Each of the four conditions contained 30 pairs judged by six raters, yielding 180 responses per condition and 720 unique responses overall. Thirty-eight unclear responses were excluded, leaving 682 valid judgements (Table 3). Three raters used the unclear option on 14%, 15% and 2% of trials; the other three never used it. Eighty-six pairs had valid responses from all six raters, 30 from five and four from four.

**Table 3**

*Response counts in the observer pilot*

| | Pairs | Submitted | 'unclear' | Analysed | Same |
| --- | --- | --- | --- | --- | --- |
| inventory, same unit | 30 | 180 | 7 | 173 | 97 |
| inventory, different units | 30 | 180 | 13 | 167 | 40 |
| control, same unit | 30 | 180 | 9 | 171 | 43 |
| control, different units | 30 | 180 | 9 | 171 | 50 |

Leaving out each rater in turn gave an inventory pair-type difference of 30–34 points and an interaction of 33–39 points. Pairwise rater agreement averaged 67%, ranging from 56% to 77%. On the 86 complete pairs, the single-rater intraclass correlation was .31, interval .21–.40, and the mean-rater coefficient was .73. The single-rater coefficient was .37 for inventory pairs and .21 for control pairs. These estimates indicate limited agreement in this small convenience sample.

Free-text descriptions were less consistent. The model's pairwise similarity score averaged 4.4 out of 10 for two descriptions of the same clip, interval 4.2–4.5 across 1,311 pairs. Scores averaged 3.4 for different clips from one unit and 2.9 for clips from different units. All three contrasts excluded zero. Identical descriptions scored 10.0, and a blind manual rescore of 260 pairs correlated with the model scores at Spearman's rho = .85.

The collective instrument considered all available descriptions of a clip together. It assigned a single shared reading to a small minority of clips and compatible descriptions of the same moment to a majority (Supplementary Section S7). Exact percentages depend on the scoring boundary and are not directly comparable with earlier analysis versions, in which both the judging model and the eligible clip set changed. Neither description-scoring method showed greater agreement for an individual inventory clip than for a control clip.

### *5.5 Verbal context and turn position*

Most listener units occurred across several verbal-context categories; the most frequent category rarely accounted for one third of a unit's events. The overall association between listener unit and category was small, with normalised mutual information of .072 compared with .034 under role-matched shuffles. The qualitative result was unchanged with 32 or 57 categories and with either labelling model.

Under block-balanced inference, position contributed 2.9% of category entropy beyond unit identity. None of 10,000 null replicates reached the observed statistic, $p = .0001$. Unit identity contributed 0.13% beyond position, with 553 null replicates at least as large, $p = .055$. An earlier calculation on all 3,523 categorised events, which ignored participant and conversational dependence and used a null on a different averaging scale, gave 1.9% and 4.6%, respectively. The change cannot be attributed to dependence alone, because block balancing also changes sample size, weighting and table sparsity.

The block-balanced result provides evidence for an association with position. It does not establish an additional association with unit identity at the conventional .05 threshold. Nor does it show that facial form has no meaning: the outcome is a noisy model-generated category based on words alone. L17 illustrates the range of contexts within a unit. Its 966 events were categorised as active listening in 40% of cases, processing new information in 11%, empathy in 10%, and several other activities in the remainder.

### *5.6 Similarity of form and similarity of position*

Chovil (1989) reported no typical anatomical pattern for most coded linguistic functions, with an exception for brows. The present analysis addresses a related but narrower question using turn position rather than annotated function. Across the 276 pairs of listener units, similarity of whole-face prototypes was not associated with similarity of position profiles, Mantel $r = .04$, $p = .61$ (Figure 6).

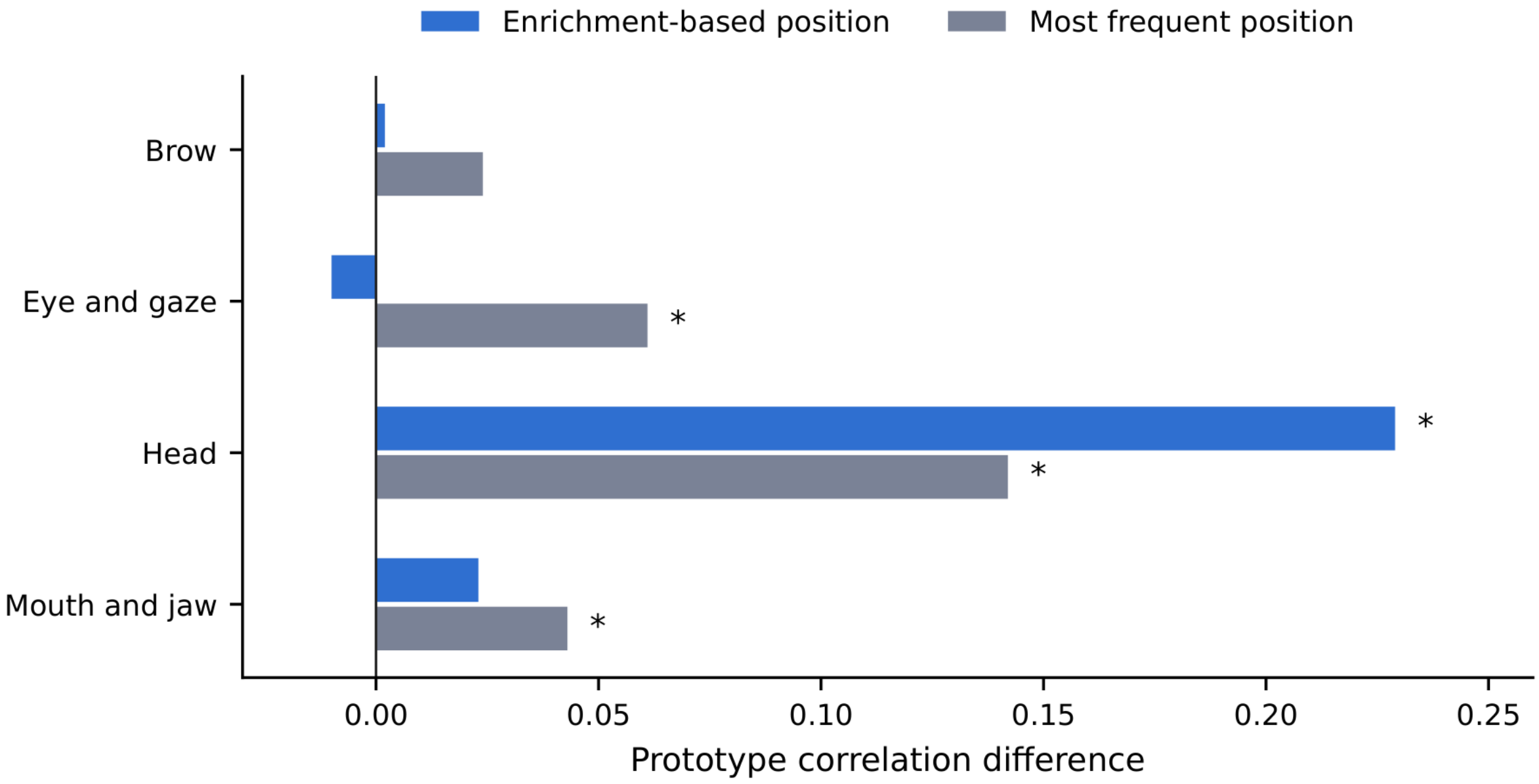

**Fig. 6** Regional prototype similarity for units assigned to the same versus different turn positions. Bars show the difference in mean correlations under enrichment-based and most-frequent-position assignments. Asterisks indicate uncorrected $p < .05$ within the displayed tests. Whole-face prototype and position-profile similarity had Mantel $r = .04$, $p = .61$; no direct test of regional differences is shown

The regional analyses gave the clearest evidence for head movement (Table 4). Units assigned to the same position had head-prototype correlations .229 higher than other pairs under the enrichment-based assignment, $p = .005$, and .142 higher under assignment by the most frequent position, $p = .037$. The head-region Mantel correlation was .21. Leaving out individual units gave differences of .105–.213, whereas removing the three gross head-displacement units reduced the difference to .045. Much of the association thus reflected a broad contrast between relatively still-headed blinks or gaze lowering during partner speech and head movement during pauses.

Brow similarity did not distinguish shared positions under either assignment. Some other regions showed evidence under one assignment only. Because regions were not compared directly, these results locate evidence within the current analyses without establishing that one region's association is statistically stronger than another's.

**Table 4**

*Prototype similarity for units sharing a conversational position*

| Region (channels) | By over-representation | By where the unit occurs most | Mantel r |
|---|---|---|---|
| brow (7) | +0.002 ($p = 0.98$) | +0.024 ($p = 0.51$) | −0.03 |
| eye and gaze (16) | −0.010 ($p = 0.89$) | +0.061 ($p = 0.03$) | −0.00 |
| head (6) | +0.229 ($p = 0.005$) | +0.142 ($p = 0.04$) | +0.21 |
| mouth and jaw (30) | +0.023 ($p = 0.35$) | +0.043 ($p = 0.04$) | +0.05 |

| Region (channels) | By over-representation | By where the unit occurs most | Mantel r |
| --- | --- | --- | --- |
| whole face (71) | +0.028 ($p = 0.38$) | +0.043 ($p = 0.02$) | +0.04 |

*Note.* The first two columns report mean prototype correlation for pairs sharing a position minus the mean for other pairs. The final column relates prototype and position-profile similarity using a Mantel statistic.

### *5.7 Voice context and event sequences*

Voice activity distinguished three broad listener contexts. L5 occurred around shared voicing and raised intensity, consistent with shared laughter. L17, L10, L22, L23, L16 and L2 occurred mainly while the partner was speaking and the listener was silent, with the partner voiced in 33–45% of nearby frames. L9, L11, L18, L19, L24 and L26 occurred during pauses on both sides. Across the 13 shared full-inventory units, mean partner voiced share correlated at .91 between English and Dutch. Prosody retrieval showed a weaker event-level association than the cross-recording results alone suggested (Supplementary Section S5).

The conditional entropy of the next listener unit given the current unit was 2.09 bits, compared with $2.91 \pm 0.03$ under within-recording permutation; marginal entropy was 3.48 bits. Repetition accounted for much of this dependence, with 1,227 same-unit transitions against 823 expected. Some transitions exceeded chance, but the segmenter can split a continuous head movement when its energy falls below the offset threshold. Across participants, the only robust sequence regularity was laughter following laughter.

### *5.8 Prediction of subsequent speech*

Turn state alone predicted partner speech onset within two seconds after a listener event with an area under the receiver operating characteristic curve (AUC) of .83. Adding unit identity improved held-out log-likelihood by 1.5% of outcome entropy, with a participant interval of 0.6–2.2% and permutation $p = .048$. The gain was 1.4% with the delayed anchor and 2.2% in the full inventory. Continuous embeddings gave a similar gain; kinematic features gave less.

On the common subset used to compare information sources, the partner's preceding words added 2.8% of entropy, both participants' prosody added 4.3%, and unit identity added 2.4% (Table 5). Adding the unit to words and prosody together improved the estimate by approximately 1%, with an interval including zero. Facial units therefore supplied a modest timing signal, and their incremental value beyond words and prosody remained uncertain. At unit level, L3 preceded partner onset in 40% of cases against 28% expected, and L17 in 63% against 52%; both had $q = .02$ after correction.

**Table 5**

*Prediction of partner speech onset within two seconds on a common subset of 3,331 listener events*

| Source added to the turn state | AUC | Gain (nats) | % of entropy |
|---|---|---|---|
| none | 0.813 | NA | NA |
| partner's words (8 s) | 0.826 | +0.019 (+0.001, +0.044) | 2.8 |
| both voices' prosody (2 s) | 0.836 | +0.028 (+0.016, +0.043) | 4.3 |
| unit identity | 0.827 | +0.016 (+0.006, +0.023) | 2.4 |
| words + prosody | 0.845 | +0.042 (+0.027, +0.066) | 6.3 |
| words + prosody + unit | 0.850 | +0.049 (+0.032, +0.068) | 7.4 |

*Note.* Gains are relative to the turn-state model; intervals are 95% intervals over participants. Sample restriction explains the difference between the baseline AUC here and the broader timing analysis.

The timing analysis was then repeated on previously unused participants with the encoder, inventory, assignment procedure and analysis fixed. A dated repository protocol specified separate criteria for discrete units and a continuous embedding summary: a gain of at least 1% of outcome entropy with a 95% interval excluding zero. It also specified an above-expected partner-onset association for L3. The protocol was recorded privately before held-out analysis, not deposited in a public registry. A dated amendment added the delayed-anchor analysis.

The held-out sample comprised 623 complete interactions and 1,246 participant recordings, of which 1,244 could be processed. It included 335 participants and 63.6 hours of video. The frozen pipeline detected 15,950 listener events and assigned 31% to a unit. Unit frequencies correlated at .99 with discovery frequencies (Figure 7). Discrete identity improved prediction by 1.8% of entropy, or 0.0098 nats, with a 95% interval of 0.0003–0.0169 nats. The continuous embedding summary gave a gain of −1.0%. Thus the discrete-unit criterion was met, while the embedding criterion was not; the protocol's joint criterion for both representations was not met.

L3 showed the same direction of association with partner onset, ratio 1.36, but $q = .17$ did not meet its prespecified corrected threshold. Two other, unregistered unit associations recurred: L17 preceded partner onset above expectation, ratio 1.22, and L11 preceded it less often, ratio .41; both had $q = .005$. L11 was also associated with the listener's own subsequent onset. These unit-specific findings are exploratory.

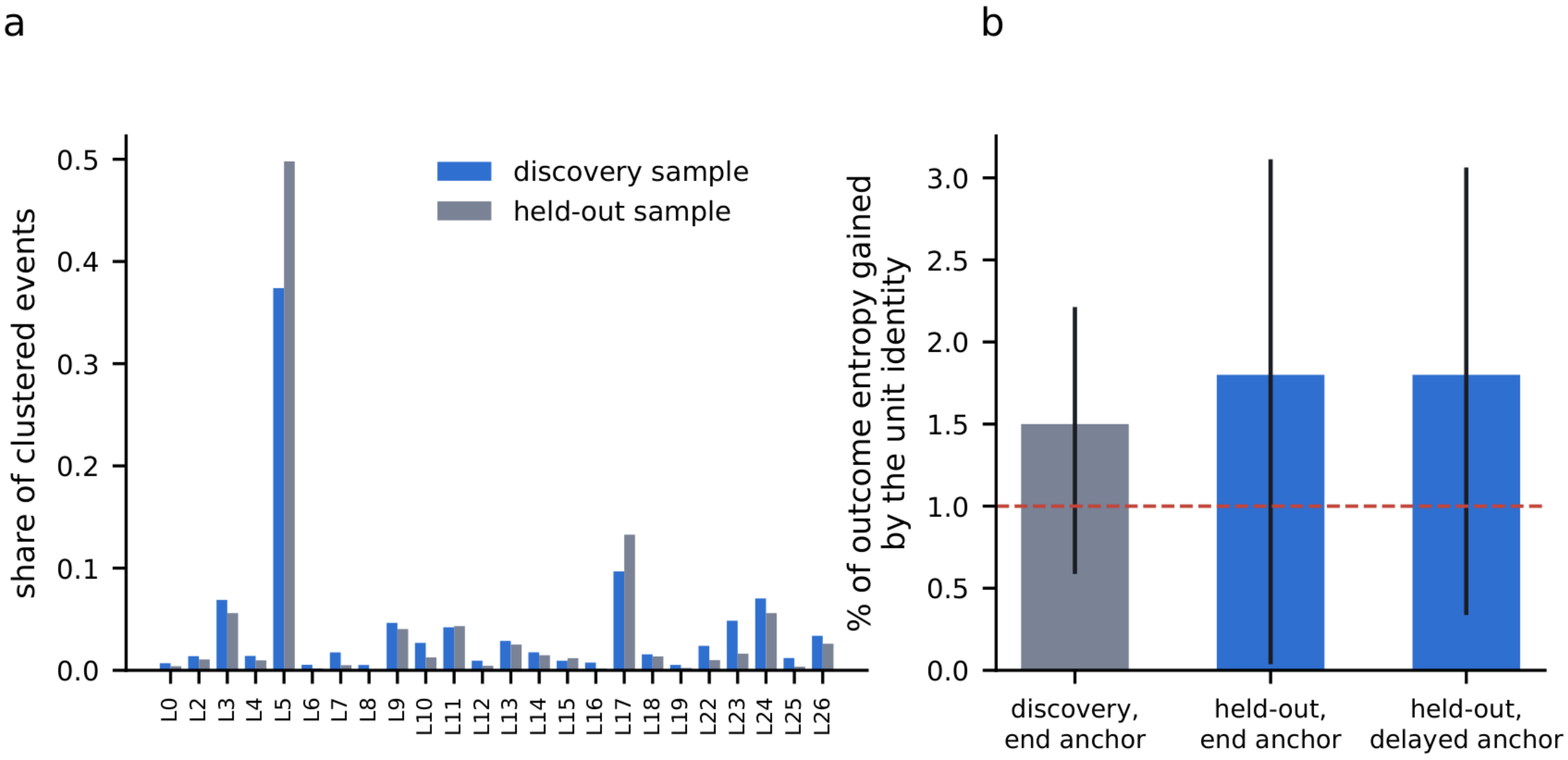

**Fig. 7** Discovery and held-out timing results. Panel a shows unit frequencies among assigned events. Their correlation is .99. Panel b shows the gain from discrete identity over the turn-state model, as a percentage of outcome entropy, with 95% participant-component bootstrap intervals. The dashed line marks the prespecified 1% point-estimate threshold; success also required an interval excluding zero. The protocol was dated in the project repository and was not publicly preregistered. The coordination comparison is reported separately in Table 11

### *5.9 Clustering manual movement*

After event selection and posture filtering, the manual embeddings formed two clusters across minimum cluster sizes from 10 to 80. They contained 11,046 and 1,483 events, leaving eight unassigned events. The manual surrogate runs returned 2–13 clusters, median 4.5. The observed manual partition therefore did not exceed the structure produced by its Gaussian reference, unlike the facial partitions (Table 6; Figure 2).

**Table 6**

*Observed cluster counts and covariance-matched surrogate counts*

| | Real partition | Surrogate over 20 draws |
|---|---|---|
| face, full event set (86,477 events) | 27 | median 3, range 2–8 |
| face, listener side (30,202) | 27 | median 2.5, range 2–11 |
| hands, corrected events (12,537) | 2 | median 4.5, range 2–13 |

*Note.* Listener counts are before the three tracking-artifact clusters were excluded. Each surrogate distribution contains 20 runs.

Both manual preprocessing steps materially changed the analysis. Among all 40,949 arm-energy peaks, only 17% brought a wrist above shoulder height, and the median peak left the hands 1.19 shoulder widths below the shoulder line. Without posture filtering, ten resting-position channels explained 62% of the variance separating clusters, compared with 16% for 88 hand-shape channels. Earlier partitions and their controls are retained in Supplementary Section S6.

The absence of a comparable manual inventory could reflect continuous variation in hand movement, categories dependent on speech, or limitations of the representation and event detector. The current comparison does not distinguish these explanations. Subsequent analyses therefore use manual movement as a timed event stream without assigning gesture categories.

### *5.10 Own and partner hand alignment*

The coordination analyses used subsets of the 9,983 retained listener events (Table 7). Pair-count analyses and the head and gesture-rate controls used 8,893 events from 1,689 recordings with own-hand events available. Speech-matched and direct difference analyses additionally required partner gestures and usable voice activity, leaving 8,303 events in 1,530 recordings. The gaze analysis required a usable partner face track and used a separate subset of 9,080 events in 1,697 recordings. All 24 facial units were represented in each subset.

**Table 7**

*Listener-event inclusion in the coordination analyses*

| Step | Listener events | Recordings |
| --- | --- | --- |
| detected listener events | 30,202 | 2,244 |
| admitted to a listener cluster | 10,360 | |
| less the three tracking-artefact clusters (§5.1) | 9,983 | |
| less those whose own recording yields no gesture events | 8,893 | 1,689 |
| less those whose partner's recording yields none, or lacks usable voice activity | 8,303 | 1,530 |

Across the 8,893-event subset, there were 1,278 overlapping own-hand pairings against 1,400 expected under circular shifting, ratio .91, $p = 1.00$. There were 1,742 partner-hand pairings against 1,432 expected, ratio 1.22, $p = .0005$ (Table 8).

**Table 8**

*Overlapping facial–manual pairings in the discovery sample*

| | Own hands | Partner's hands |
| --- | --- | --- |
| observed | 1,278 | 1,742 |
| expected under the shift null | 1,400 | 1,432 |
| ratio | 0.91, $p = 1.00$ | 1.22, $p = .0005$ |

Only L5 exceeded the Bonferroni threshold across 24 units, with a ratio of 1.42 across 867 pairings. L16 and L4 had ratios of 2.09 and 1.72 and met uncorrected thresholds only. The main inference concerns the aggregate comparison; most individual units provided too few pairings for precise estimates.

### *5.11 Coordination controls*

**Head movement.** A unit was classified as head-dominated if its largest prototype change over the two-second window, relative to the first frame, came from a head-pose channel rather than a blendshape. Head angles were divided by ten, following the scaling of prototype space. Twelve units met this criterion: L3, L10, L11, L12, L15, L16, L18, L19, L23, L24, L25 and L26. Excluding them left 5,753 events in 1,438 recordings. The partner-hand ratio was 1.29, $p = .0005$, and the own-hand ratio was .98, $p = .75$ (Table 9). Two retained units exceeded chance individually. The association persisted among units dominated by non-head channels, although this does not isolate a single facial component as its source.

**Table 9**

*Pairing ratios after excluding head-dominated units*

| | All 24 units | 12 units, every head-dominated one dropped |
| --- | --- | --- |
| own hands | 0.91, $p = 1.00$ | 0.98, $p = 0.75$ |
| partner's hands | 1.22, $p = .0005$ | 1.29, $p = .0005$ |

**Speech state.** On the common subset of 8,303 facial events, counted once per overlapping hand stream, speech matching reduced the partner-hand ratio from 1.22 to 1.14 and increased the own-hand ratio from .89 to .96 (Table 10). The partner-minus-own observed count difference was 524, compared with expected differences of 87 under circular shifting and 270 under speech matching. Both direct difference tests gave $p = .0005$.

**Table 10**

*Direct comparison of own and partner alignment under two nulls*

| | Free shift | Speech-matched shift |
| --- | --- | --- |
| own hands | 0.89 ($p = 1.00$) | 0.96 ($p = 0.93$) |
| partner's hands | 1.22 ($p = .0005$) | 1.14 ($p = .0005$) |
| partner minus own, observed | +524 | +524 |
| partner minus own, expected under the null | +87 | +270 |
| p for the difference | .0005 | .0005 |
| Ratio difference | +0.33 [+0.23, +0.41] | +0.18 [+0.10, +0.27] |

*Note.* A facial event is counted once per hand stream regardless of the number of overlapping gestures. Brackets give 95% participant-block bootstrap intervals. Supplementary Table S9 provides estimates to three decimal places.

The difference between alignment ratios was .33, interval .23–.41, under circular shifting and .18, interval .10–.27, under speech matching. Ratios, count differences and ratio differences used the same 2,000 null draws. These findings support stronger partner alignment under both references. They do not establish an absence of within-person coordination. Matching coarse speech state also leaves possible common influences from prosody and finer utterance structure unresolved.

**Gesture frequency.** Restricting the analysis to recordings at or above the median of 2.1 gestures per minute left 4,527 facial events in 834 recordings. The own-hand ratio was .92, $p = 1.00$, and the partner-hand ratio was 1.20, $p = .0005$. The direction persisted where gestures were more frequent. Different gesture counts still preclude treating the two tests as equally powered.

**Gaze.** Matching partner gesture onsets on the gaze proxy reduced the ratio modestly from 1.218 under the free shift to 1.182, $p = .0005$. Of 11,349 partner gesture onsets, 44% occurred in gaze-toward frames, compared with a 49% base rate; listener facial onsets occurred in such frames 42% of the time. Replacing gestures with gaze-toward bouts gave 5,216 overlaps against 6,000 expected, ratio .87. The one-sided p value of 1.00 indicates no excess in the tested direction, not no relationship with gaze. These results apply to the head-and-eye deviation proxy, which was not a calibrated measure of gaze direction.

**Temporal order.** The partner's gesture apex preceded the facial apex in 60.2% of 1,742 pairings, with a median lag of −0.57 seconds. The shifted reference already yielded 56.9% because of event durations and overlap geometry. The excess was therefore approximately 3.3 percentage points, $p = .0035$. Own-hand gestures preceded facial apices in 53.8% of 1,278 pairings, compared with 57.0% under the null, $p = .99$. The partner-hand result describes a small directional tendency and cannot be interpreted as a response latency (Figure 8).

### *5.12 Coordination in previously unseen conversations*

The frozen facial and manual pipelines were applied to the held-out conversations used for the timing analysis. No encoder, inventory, threshold or null procedure was refitted. Processing yielded 15,916 manual events and an alignment subset of 3,994 listener facial events in 811 recordings. Requiring usable voice activity for both participants left 3,544 facial events in 671 recordings.

Table 11 uses the same event-once statistic and inclusion conditions in both samples. Partner alignment remained greater than own alignment under both nulls. The held-out difference between ratios was .44, interval .31–.56, under circular shifting and .31, interval .21–.42, under speech matching. Both direct difference tests gave $p = .0005$. The point estimates were larger than in discovery, although no formal between-sample difference is claimed.

**Table 11**

*Coordination estimates in discovery and held-out samples*

| | Discovery (8,303 events) | Held out (3,544 events) |
|---|---|---|
| own hands, free shift | 0.89 | 0.87 |
| partner's hands, free shift | 1.22 | 1.30 |
| own hands, speech-matched | 0.96 | 0.94 |

| | Discovery (8,303 events) | Held out (3,544 events) |
|---|:---:|:---:|
| partner's hands, speech-matched | 1.14 | 1.25 |
| Ratio difference, free shift | +0.33 [+0.23, +0.41] | +0.44 [+0.31, +0.56] |
| Ratio difference, speech-matched | +0.18 [+0.10, +0.27] | +0.31 [+0.21, +0.42] |

*Note.* Brackets give 95% participant-block bootstrap intervals. Ratios were calculated from the same null replicates within each analysis; displayed differences may vary slightly from subtraction of rounded entries.

This analysis validates the coordination comparison on different participants with a fixed pipeline. It was not covered by the advance timing protocol and is not a preregistered confirmatory test. The additional head, gesture-frequency, gaze, order and verbal-context analyses were not repeated in the held-out sample.

### *5.13 Manual activity and verbal context*

Partner manual activity had a small association with verbal category after conditioning on facial unit and turn position. The analysis included 3,220 events in 483 blocks, with 27 categories and an entropy of 3.98 bits (Table 12). Excess information was .15% when conditioning on unit identity, .44% when conditioning on position, and .67% when conditioning on both.

**Table 12**

*Partner manual activity and verbal category under conditional analyses*

| Held fixed | Excess over the null | p |
|---|:---:|:---:|
| the facial unit | +0.15% | 0.0010 |
| position in the turn | +0.44% | 0.0002 |
| both | +0.67% | 0.0002 |

The speaker-side comparison showed no corresponding excess for a person's own hand movements and own facial events. Estimates under the three conditioning schemes were −.32%, −.58% and −.66%, with $p = 1.00$ throughout. These small effects concern whether manual movement was present, not what the gesture meant. They provide a further description of context but do not show that gestures determine the interpretation of facial units.

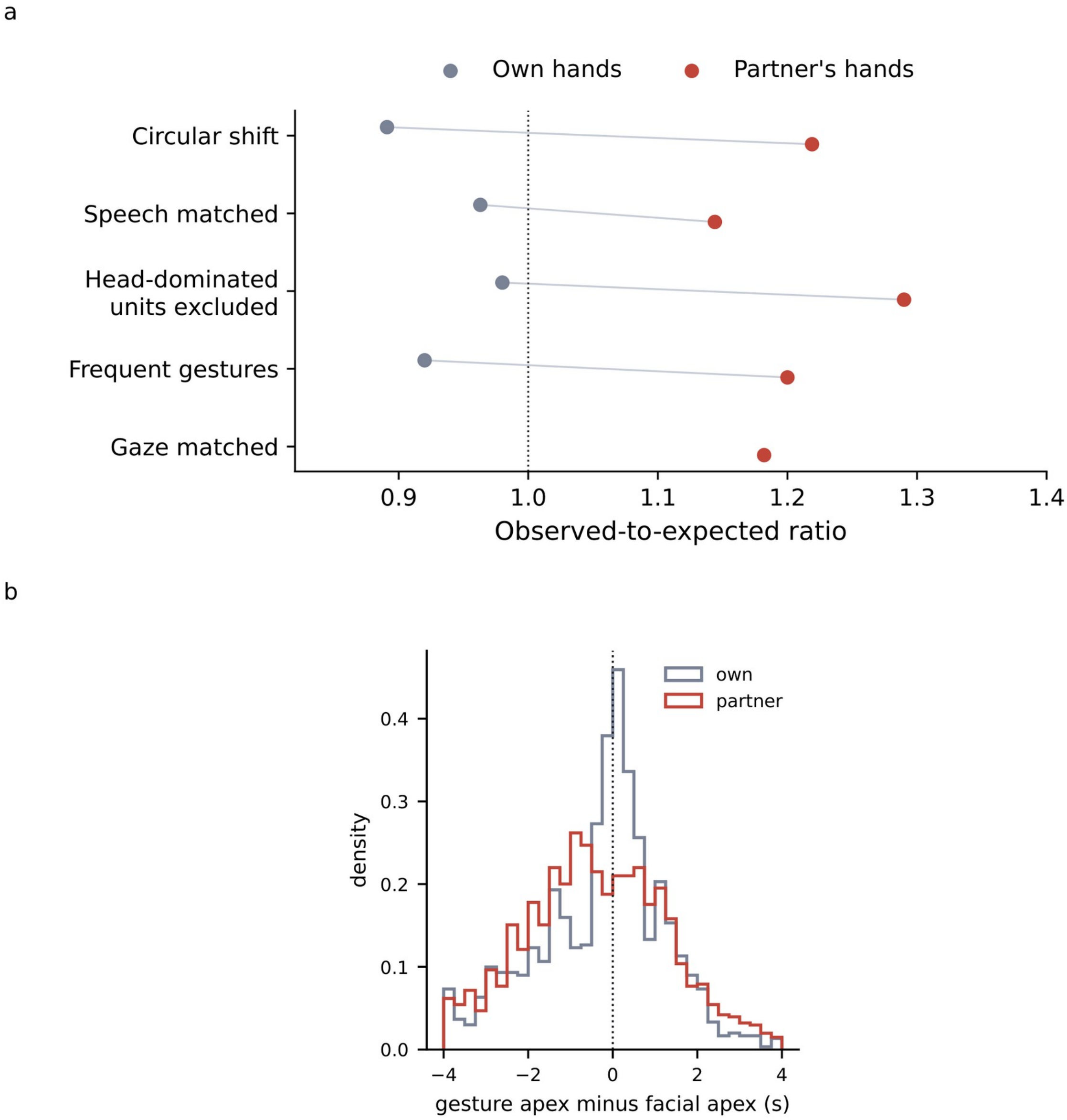

**Fig. 8** Facial–manual alignment and temporal order. Panel a shows own-hand and partner-hand observed-to-expected ratios. Circular and speech-matched rows use the event-once statistic on 8,303 facial events; head and gesture-frequency controls use pairing counts on their respective subsets, and gaze matching uses its separate face-track subset. These rows should therefore not be interpreted as estimates from one common sample. Panel b shows the observed lag distributions. Negative values indicate an earlier manual apex. The partner-first share was 60.2%, compared with 56.9% under shifted pairings; own-hand values were 53.8% and 57.0%

## 6 Discussion

### *6.1 Recurring movement forms*

The analyses identified recurring facial trajectories across participants without using semantic labels to define them. Temporal information mattered: static, shuffled and untrained controls did not recover a comparably stable partition. Cluster counts also exceeded those obtained from covariance-matched Gaussian surrogates. This evidence supports structure under the tested pipeline and references, while leaving its completeness and uniqueness open.

The distinction between the full and listener inventories is important. The full partition was highly stable on clustered events. Listener units recurred, but membership was sensitive to resampling, and three of ten resamples collapsed to a much coarser partition. The listener catalogue should therefore be treated as a useful set of recurring forms with uncertain boundaries. It covers one third of detected listener events and is not an exhaustive classification of facial behaviour.

The prototypes resemble movements described in conversational research, while adding quantitative trajectories, coverage and stability estimates. Head movement broadens that comparison. Chovil's (1989) inventory excluded isolated head movements and smiles that were difficult to score. Here, gross head displacement accounted for much of the observed association between movement shape and turn position. A face-only anatomical definition would consequently omit relevant variation in these data, although the regional analyses did not test whether head effects exceeded other regions directly.

English and Dutch prototypes were similar within jointly learned clusters, and the separate transfer analysis assigned some Dutch events to English listener units. Neither result warrants a language-general repertoire claim. The frozen transfer was concentrated in a few units, and both corpora represent Western settings and related languages. Partial agreement with SMIRK provides an additional measurement check, restricted to the events that both systems clustered.

### *6.2 Context and interpretation*

Facial units occurred in several transcript-derived contexts. Once turn position was held fixed, their additional association with the verbal categories did not reach significance under block-balanced inference. Position retained an association after unit identity was held fixed. This supports attending to when a form occurs, while giving no basis for treating its semantic contribution as absent. The categories were noisy language-model judgements of transcripts, not direct measures of meaning or intention.

This pattern is compatible with accounts of facial displays as gestures integrated with speech (Bavelas & Chovil, 2000, 2018). Stable conversational forms, including discourse particles and feedback sounds, can have distributions of uses rather than one invariant interpretation. That analogy is useful for describing the results, but the study does not establish that facial units have the grammatical status of spoken particles.

The observer pilot adds limited evidence. Raters distinguished within-unit from between-unit pairs on a communicative-function task, while their descriptions of individual clips only partly converged. Because both tasks asked about function, the study cannot show that raters recognise a movement form that they cannot name. A larger study should measure perceived form and inferred function separately, with independently recruited raters and an appropriate ethics review.

### *6.3 Coordination across participants*

Listener facial events aligned more closely with partner hand movements than with the listener's own hand movements. The comparison persisted after matching gesture onsets to coarse speech state and was reproduced in unseen participants with the pipeline fixed. Excluding head-dominated units also preserved partner alignment in the discovery sample. These findings extend work on cross-person head, gaze and manual coordination to a facial representation that includes eye and mouth movement.

Shared tracking error is one possible explanation because face and body measurements originate in monocular video. Errors tied to one participant's recording could affect that person's face and hands together. The stronger association instead crossed cameras and recordings, which is evidence against that specific explanation. It does not exclude synchronised recording errors, remaining measurement confounds or common conversational causes.

The choice of reference also matters. Fauviaux et al. (2024) used pseudo-dyads for cross-person comparisons and short-segment shuffling for within-person comparisons. Such references preserve different temporal properties, so their resulting coupling estimates cannot be assumed directly comparable. The present study applies the same null family to both hand streams and shows that the own-hand estimate changes when speech state is matched. Directly testing the difference avoids treating significance in one stream and nonsignificance in the other as evidence of a difference.

The effect remains observational. Coarse speech matching does not control prosody, utterance structure or every shared influence on facial and manual behaviour. The small apex-order excess indicates that partner manual events were somewhat more often earlier than expected from interval geometry; it does not identify a causal response or its latency. The result concerns relative coordination under specified nulls.

### *6.4 Uses of the representation*

The prototype catalogue may support quantitative annotation and tests of listener animation. A controller could condition movement selection on turn state and partner voice activity, using observed duration and repetition statistics. Such an application would require its own perceptual evaluation; the present study does not establish that the resulting animation would appear natural. Reviews of facial behaviour in human–robot interaction identify the need for better coverage of conversational behaviour beyond categorical emotion displays (Rawal & Stock-Homburg, 2022).

Partner hand activity is also a candidate input for predicting listener facial behaviour. Its usefulness should be tested against a facial target and suitable temporal baselines, rather than inferred from vocal-backchannel prediction. The small timing gain from facial units similarly needs to be assessed alongside speech and prosody. Neither the clustering nor the context labels justify inferring a person's intentions from the face alone.

For comparative research, the frozen inventory offers a way to distinguish variation in movement form from variation in when a form is used. Applications to other populations, including clinical groups, would require validation of tracking, assignment coverage and interpretation in those populations.

### *6.5 Limitations*

The inventory was developed primarily from studio conversations in English recorded in one country. Dutch comparisons and the small exploratory Turkish analysis broaden the description only modestly. All coordination results are from the English corpus and one recording setup. Additional languages, recording environments and populations are needed before making wider claims.

The embeddings retain identity information. Participant-level controls reduce some consequences of this dependence but do not remove it from the representation. Event detection also shapes the trajectories and sequential statistics: thresholds influence onset–offset asymmetry, and continuous movements may be segmented into several events. Coverage and instability further limit any interpretation of the inventory as a complete repertoire.

The verbal labels and both free-description scoring instruments used language models. Their errors may be systematic, and agreement between two instruments using the same model is not independent validation. The observer pilot contains six volunteers aged 20–25, recruited by convenience. It was not designed to estimate population-wide interpretation, and its institutional-review status is disclosed in the Declarations section.

The manual detector selects substantial wrist excursions and does not classify gesture meaning. Failure to recover a manual inventory may result from that selection, the features or the learning objective. Speech and gaze controls are coarse, and no excess under a one-sided own-hand test is not evidence of no within-person coordination.

Finally, most choices were developed using the discovery sample. The private timing protocol supported a prospective test, but only the discrete-unit component met its criterion; the continuous embedding and L3 hypotheses did not. The coordination comparison was subsequently applied once to held-out participants without refitting, outside that protocol. Other coordination controls remain discovery-sample findings. These distinctions constrain the strength of the conclusions.

## 7 Conclusion

Temporal facial geometry yielded recurring movement patterns in natural conversation, with stronger stability in the full inventory than in the listener subset. Turn position was associated with transcript-derived context, and discrete facial units provided a small timing benefit in unseen conversations. Listener facial events also aligned more closely with partner hand movements than with their own under two temporal references, including one matched on speech state. The results support studying facial forms together with their conversational placement and the partner's behaviour. Their meanings, causal relations and generality remain questions for further study.

## Protocol documentation

The timing protocol was written on 17 September 2026 and committed to the project repository with paths and SHA-256 hashes of frozen artefacts. It was not filed in a public registry. The protocol and its dated amendment document the planned hypotheses and the added delayed-anchor analysis. Research uses of Gemma 4 31B instruct for context labelling and description scoring are described in Methods and Supplementary Sections S4 and S7.

## Supplementary information

The supplementary information appended to this preprint provides technical details, source-run locations and Tables S1–S15.

# Declarations

## *Funding*

The author received no funding for this research, authorship or preparation of the article. The work was self-funded.

## *Competing interests*

The author is employed by Acıbadem Healthcare Group. This research was conducted independently, and the employer had no role in the work. The author reports no other contributions or funding for this research.

## *Author contribution*

Furkan Bekmezci was responsible for conceptualisation, methodology, software, data processing, analysis, investigation, interpretation, visualisation and manuscript preparation. No other person contributed to the research. The assistance of AI tools is disclosed separately below.

## *Use of AI tools*

Claude was used to assist with drafting, coding and analysis. OpenAI Codex was used to revise the English text, check references and prepare the submission documents. These tools are not authors. Furkan Bekmezci remains responsible for the study, its interpretation and the final text.

The study used locally run Gemma 4 31B instruct for transcript-derived labels and observer-description scoring. A separate reliability comparison used TypeSafe Jev through the API alias jev-latest on 17 September 2026. This alias does not identify an immutable model version, limiting exact replication of its responses. These research methods are described in the manuscript and supplement, separately from writing assistance.

## *Ethics and consent*

The corpus analyses used Seamless Interaction and IFADV under their respective licences. The supplied study documentation states that the original corpora were collected with participant consent for research use. No re-identification was attempted. Raw participant video, per-frame landmarks and identity-bearing event embeddings are not redistributed. Context labelling with the main language model was performed locally.

The observer pilot was not reviewed by an institutional ethics board. No institutional determination of exemption was sought or obtained. It was conducted as a feasibility study of judgements of silent video clips. Eight volunteers began the study and six completed both stages; the six completers were aged 20–25 and were approached directly by the author. None otherwise contributed to the research, and they had not seen the inventory or been told the tested contrast.

Participation was voluntary and unpaid. Each participant accepted a consent screen describing the purpose, the absence of direct identifiers and the right to stop. The study collected age, gender and vision status, but no names or free-form identifying details. The tables use presentation identifiers rather than study tokens. No claim of institutional approval or formal exemption is made. A larger recruited study has not been conducted; appropriate ethics review would be sought before that study.

### *Consent for publication*

The figures contain aggregate plots and schematic representations, rather than identifiable participant photographs or video frames. Individual-level participant video is not included in the preprint.

### *Data and code availability*

An anonymised review copy of the processing and analysis code, stored analysis outputs, unit catalogue and prototypes, observer-study application and dated timing protocol is available without sign-in at https://anonymous.4open.science/r/conversational-facial-units-B339. Supplementary Section S0 identifies the working paths and source runs. On acceptance, the materials will be deposited in a public archive with a DOI.

Raw video, per-frame landmarks, event embeddings and event-level transcript labels are excluded from the review copy because they can retain identity information. The corpora must be obtained from the Seamless Interaction and IFADV distributors under their licences. Analyses requiring excluded representations must regenerate them from the corpora.

# Supplementary information

*Recurrent facial movements and interpersonal coordination in natural conversation*

This supplement provides technical details and numerical tables for the manuscript. Sections S0–S7 describe the analysis materials, facial and manual representations, contextual analyses and observer pilot. Repository paths identify the source runs for the reported results.

## S0 Analysis materials and source runs

Table S1 records paths in the working analysis repository. In the anonymised review copy (https://anonymous.4open.science/r/conversational-facial-units-B339), code is under code/, stored runs under artefacts/, and the protocol under paper/preregistration.md. The repository README describes the packaged contents.

**Table S1**

*Paths in the working repository*

| Artefact | Path in the repository |
| --- | --- |
| processing and analysis pipeline, with the configuration and seed of every run | convface/, scripts/ |
| the listener behaviour library (prototypes, durations, voice context) | runs/library/geo_fold_listen/library.json |
| unit catalogues and per-unit tracking validity | runs/library/geo_fold_listen/ |
| verbal-context categories and the phrases behind them | runs/llm_labels/ |
| the manual representation and its event segmentation | convface/body/skeleton.py, scripts/build_gesture_events.py |
| alignment, control and confirmatory outputs | runs/eval/ |
| the human-study application and its instruments | apps/annotate/ |
| the pre-specified confirmatory protocol and its frozen artefact hashes | docs/PREREGISTRATION.md |

Raw video, per-frame landmarks, event embeddings and event-level transcript labels are not included in the review copy because they can retain identity information. The original corpora must be obtained from their distributors under their respective licences. Analyses that require excluded representations must regenerate them from those corpora. Summary outputs support inspection of the reported results but cannot, by themselves, reproduce every processing stage.

## S1 Clustering and the listener catalogue

UMAP reduced the event embeddings to ten dimensions with cosine distance and 30 neighbours. HDBSCAN used a minimum cluster size of 50, minimum samples of 10 and excess-of-mass selection. Parameter selection compared minimum cluster sizes of 25, 50 and 100 under leaf and excess-of-mass selection. The selection criterion was participant-resampling stability rather than an internal cluster index. Leaf selection is identified separately wherever it was used.

For stability analysis, the reduction and clustering were refitted after retaining 80% of participants. Labels were compared on events shared by the resamples. The clustered-event adjusted Rand index considers only events assigned in both partitions. Including the noise label additionally measures consistency in which events are assigned. The full inventory had a clustered-event ARI of .96. Corresponding listener values were .74 on clustered events and .34 with noise included, with 65% agreement on clustered-versus-unassigned status. Seven of ten listener resamples returned 19–26 units, while three collapsed to two units.

The listener catalogue contains 24 units after excluding three clusters with low tracking validity. Table S2 retains the source catalogue's numerical precision. The listed largest blendshape changes describe two prominent channels, not the complete trajectory. Head pitch is reported at the apex; other head channels also contribute to some units.

**Table S2**

*Complete listener catalogue*

Source file: runs/library/geo_fold_listen/library.json

| Unit | Events | People | Duration (s) | Head pitch (°) | Largest blendshape changes | Tracked share |
| --- | --- | --- | --- | --- | --- | --- |
| L5 | 3733 | 819 | 1.67 | -1.1 | eyeLookDownRight +0.18; eyeLookDownLeft +0.17 | 1 |
| L17 | 966 | 354 | 0.87 | -0.6 | eyeBlinkLeft +0.47; eyeLookDownLeft +0.47 | 1 |
| L24 | 702 | 390 | 1.13 | 6 | eyeBlinkLeft +0.47; eyeLookDownLeft +0.47 | 1 |
| L3 | 688 | 375 | 1.13 | -5.5 | eyeLookDownLeft +0.14; eyeBlinkLeft +0.09 | 1 |
| L23 | 484 | 302 | 2.8 | -4.3 | eyeLookDownLeft +0.19; eyeLookDownRight +0.17 | 1 |
| L9 | 463 | 293 | 1.07 | 0.2 | eyeLookInRight +0.42; eyeLookOutLeft +0.38 | 1 |
| L11 | 420 | 270 | 1.2 | 0.3 | eyeLookOutRight +0.24; eyeLookInLeft +0.22 | 1 |
| L26 | 337 | 216 | 2.8 | 5.5 | eyeLookDownLeft +0.37; eyeLookDownRight +0.35 | 1 |
| L13 | 287 | 185 | 1.07 | -2.8 | browInnerUp +0.34; browOuterUpRight +0.26 | 1 |
| L10 | 268 | 186 | 1.13 | -2.6 | mouthShrugLower +0.26; eyeLookDownLeft +0.25 | 1 |
| L22 | 239 | 174 | 2.63 | -1 | eyeLookDownLeft +0.20; eyeLookDownRight +0.18 | 1 |
| L14 | 176 | 80 | 1.13 | -1.6 | eyeLookDownLeft +0.31; eyeLookDownRight +0.27 | 1 |
| L7 | 175 | 29 | 3 | -0.9 | eyeBlinkLeft +0.30; eyeLookDownRight +0.26 | 1 |

| Unit | Events | People | Duration (s) | Head pitch (°) | Largest blendshape changes | Tracked share |
|---|---|---|---|---|---|---|
| L18 | 156 | 79 | 1.87 | 3.9 | eyeBlinkLeft +0.44; eyeLookDownLeft +0.39 | 0.87 |
| L4 | 140 | 104 | 1.13 | 0.4 | eyeLookDownLeft +0.28; eyeLookDownRight +0.27 | 1 |
| L2 | 138 | 97 | 1.07 | 0.6 | eyeBlinkRight +0.26; eyeLookDownRight +0.22 | 1 |
| L25 | 120 | 94 | 2 | 4.4 | eyeBlinkLeft +0.18; eyeBlinkRight +0.17 | 1 |
| L12 | 94 | 77 | 1.27 | -3.2 | eyeLookDownLeft +0.28; eyeLookDownRight +0.26 | 1 |
| L15 | 93 | 57 | 2.47 | 0.8 | eyeBlinkLeft +0.26; eyeLookDownLeft +0.17 | 1 |
| L16 | 76 | 60 | 1 | -4.9 | eyeLookDownLeft +0.28; eyeLookDownRight +0.27 | 1 |
| L0 | 69 | 53 | 1.13 | -1.7 | mouthRollLower +0.17; eyeBlinkRight +0.14 | 1 |
| L6 | 54 | 45 | 1 | 0.6 | eyeLookDownRight +0.41; eyeLookDownLeft +0.39 | 1 |
| L19 | 53 | 34 | 2.3 | 4.1 | eyeLookDownRight +0.44; eyeBlinkRight +0.39 | 0.9 |
| L8 | 52 | 29 | 3.07 | -2.5 | eyeLookDownLeft +0.13; eyeLookDownRight +0.13 | 1 |

*Note.* Median tracked share is the median proportion of valid tracked frames in the windows around the apex. All retained units are at or above .87; 22 have a value of 1.00. Descriptive unit names in the manuscript refer to the complete prototypes, not solely to the two listed blendshape channels.

## S2 Prototype channels and timing

The prototypes are expressed as blendshape and head-pose trajectories. For comparison with FACS terminology, bilateral blendshapes were averaged and mechanically mapped to related action-unit labels; head yaw, pitch and roll were mapped to AU51–56. This is an approximate translation of model-derived channels, not independent FACS coding or validated FACS intensity scoring. No emotion classification was applied.

Table S3 reproduces the first 25 rows of the conversion output, all for L0. The full source file contains the remaining units. Values and latencies retain their source scale and precision; negative values indicate the direction of change in the underlying channel.

**Table S3**

*Example rows from the mechanical action-unit mapping*

Source file: runs/eval/literature_analyses/unit_action_units.csv

| Unit | Action unit | Value | Peak (s) | Kind |
|---|---|---|---|---|
| L0 | AU28 lip suck | 4.01 | 0 | face |
| L0 | AU17 chin raiser | 1.7 | 0.2 | face |

| Unit | Action unit | Value | Peak (s) | Kind |
|---|---|---|---|---|
| L0 | AU45 blink | 1.54 | -0.0667 | face |
| L0 | AU64 eyes down | 1.14 | -0.0667 | face |
| L0 | AU55/56 head tilt | 0.973 | 0.4 | head |
| L0 | AU63 eyes up | -0.734 | -0.0667 | face |
| L0 | AU25 lips part | -0.577 | 0 | face |
| L0 | AU53/54 head up, down | -0.497 | -0.133 | head |
| L0 | AU5 upper lid raiser | -0.485 | 0 | face |
| L0 | AU23/24 lip tightener, pressor | 0.456 | 0.2 | face |
| L0 | AU7 lid tightener | 0.413 | -0.0667 | face |
| L0 | AU26 jaw drop | 0.346 | 0 | face |
| L0 | AU51/52 head turn | -0.331 | 0.4 | head |
| L0 | AU15 lip corner depressor | 0.262 | 0 | face |
| L0 | AU14 dimpler | 0.137 | 0.133 | face |
| L0 | AU1 inner brow raiser | 0.12 | 0.6 | face |
| L0 | AU22 lip funneler | -0.119 | 0 | face |
| L0 | AU2 outer brow raiser | -0.104 | -0.333 | face |
| L0 | AU20 lip stretcher | -0.0453 | 0.2 | face |
| L0 | AU18 lip pucker | 0.0357 | -0.133 | face |
| L0 | AU29 jaw thrust | -0.0323 | 0.133 | face |
| L0 | AU4 brow lowerer | 0.021 | -0.267 | face |
| L0 | AU12 lip corner puller | -0.0173 | 0.733 | face |
| L0 | AU10 upper lip raiser | -0.0102 | 0 | face |
| L0 | AU16 lower lip depressor | -0.00717 | 0 | face |

*Note.* Peak time is in seconds relative to the event's motion-energy apex. The values are model-derived channel changes and must not be interpreted as manually coded ordinal FACS intensities.

Channels within a unit did not all peak together. For each unit and each channel changing by more than 0.05 robust-z units, the frame of greatest deviation from the pre-movement level was identified. The analysis summarised within-unit latency distributions over ten bins and used permutations of unit–channel pairs to assess systematic early or late peaks. Table S4 provides the channel-level summary. The reported p values do not support a reliable early or late ordering for the channels shown.

**Table S4**

*Channel peak times relative to the motion-energy apex*

Source file: runs/eval/literature_analyses/channel_latency_summary.csv

| Channel | Units | Median peak (s) | Difference from all | p |
|---|---|---|---|---|
| bs:eyeLookDownRight | 24 | -0.0667 | -0.0667 | 0.433 |
| bs:eyeLookUpLeft | 24 | -0.0667 | -0.0667 | 0.443 |
| bs:eyeLookDownLeft | 24 | -0.0667 | -0.0667 | 0.436 |
| head:dpitch | 24 | -0.0667 | -0.0667 | 0.437 |
| ear:r | 24 | -0.0667 | -0.0667 | 0.433 |
| bs:eyeBlinkLeft | 24 | -0.0333 | -0.0333 | 0.584 |
| bs:eyeSquintRight | 24 | -0.0333 | -0.0333 | 0.572 |
| bs:eyeBlinkRight | 24 | 0 | 0 | 1 |
| bs:eyeWideLeft | 24 | 0 | 0 | 1 |
| bs:eyeSquintLeft | 24 | 0 | 0 | 1 |
| bs:mouthClose | 16 | 0 | 0 | 1 |
| bs:eyeWideRight | 24 | 0 | 0 | 1 |
| head:dyaw | 24 | 0 | 0 | 1 |
| ear:l | 24 | 0 | 0 | 1 |
| bs:eyeLookUpRight | 24 | 0 | 0 | 1 |
| bs:browOuterUpLeft | 24 | 0 | 0 | 1 |
| motion:nomouth | 24 | 0 | 0 | 1 |
| motion:all | 24 | 0 | 0 | 1 |
| head:droll | 24 | 0 | 0 | 1 |
| bs:jawOpen | 12 | 0.0333 | 0.0333 | 0.715 |

## S3 Cross-linguistic comparisons

### *S3.1 English and Dutch*

Dutch events were embedded with the English-trained encoder and clustered jointly with English events. Separate prototypes were then calculated for each language within a unit. The cross-language correlation was compared with the correlation between English split halves and with correlations to other Dutch units. Table S5 includes all 13 units with sufficient observations in both languages. The n columns give the observations contributing to each prototype.

**Table S5**

*Prototype agreement for the 13 shared full-inventory units*

Source file: runs/eval/cross_language_mixed/prototypes.csv

| Unit | EN n | NL n | English–Dutch r | English split-half r | Rank | Candidates | Other NL r |
|---|---|---|---|---|---|---|---|
| M23 | 124 | 51 | 0.98 | 0.99 | 1 | 13 | -0.039 |
| M14 | 140 | 34 | 0.975 | 0.99 | 1 | 13 | -0.095 |
| M10 | 141 | 97 | 0.934 | 0.907 | 1 | 13 | -0.05 |
| M24 | 148 | 50 | 0.883 | 0.792 | 1 | 13 | -0.002 |
| M25 | 57 | 15 | 0.868 | 0.843 | 1 | 13 | -0.077 |
| M21 | 142 | 21 | 0.862 | 0.838 | 1 | 13 | -0.015 |
| M22 | 150 | 29 | 0.837 | 0.968 | 1 | 13 | 0.138 |
| M8 | 136 | 74 | 0.831 | 0.929 | 1 | 13 | -0.008 |
| M12 | 144 | 36 | 0.743 | 0.884 | 1 | 13 | -0.029 |
| M15 | 142 | 88 | 0.698 | 0.794 | 1 | 13 | 0.079 |
| M20 | 29 | 26 | 0.648 | 0.782 | 3 | 13 | 0.02 |
| M11 | 143 | 107 | 0.5 | 0.379 | 2 | 13 | 0.065 |
| M9 | 147 | 33 | 0.491 | 0.567 | 1 | 13 | -0.016 |

*Note.* Match rank compares the English prototype with the 13 Dutch prototypes. Split-half correlations are sampling references rather than fixed upper bounds. Shared cluster assignment contributes to the observed agreement, so this comparison does not establish independent recovery of the inventory in Dutch. The separate frozen English listener-inventory test is reported in the main text.

### *S3.2 Exploratory Turkish comparison*

Real-TurnTurk provides per-frame facial measurements and participant voice activity for six unscripted Turkish video-call conversations, involving six people. Raw video and landmarks were unavailable. Nine of the encoder's 71 input signals could not be reconstructed, so the trained encoder and its standard assignment rule could not be applied.

The exploratory analysis instead compared prototypes. Assigning an event to the prototype it most resembles and assessing agreement on the same channels would be circular. The 54 available prototype channels were therefore split into two sets. Assignment used one set and evaluation used the other. Event windows were compared with randomly selected listening windows (Table S6). The small sample and dependence among facial channels limit the interpretation; this is not a replication of encoder transfer.

**Table S6**

*Exploratory comparison of Turkish event windows and random listening windows*

Source file: runs/eval/turkish_transfer/summary.json

| Test | Control windows | Mean best r for events | Mean best r at random moments | Difference |
|---|---|---|---|---|
| Events vs random moments | 4791 | 0.479 | 0.356 | 0.123 |

## S4 Transcript-derived verbal context

The motion apex of each clustered event was aligned with both participants' word timings. The model input contained the previous, current and next turns, together with a three-second excerpt on either side of the apex and a marker on the aligned word. Gemma 4 31B instruct ran locally at temperature 0 without access to video. It generated four short descriptions: the situation, the role of the marked word, the person's likely activity at that moment, and an alternative interpretation.

The 8,971 distinct descriptions of likely activity were grouped by the same model in one prompt into 27 categories, matching the initial cluster count. Categories were named using phrases from the generated set. Phrases could be assigned or left unassigned, yielding 16,415 categorised events out of the 18,180 available to this labelling stage. These categories were used only after movement discovery.

Three checks assessed the labelling. Repeating the categorisation with 32 and 57 categories did not change the qualitative association or conditional result. A paraphrased prompt assigned 59% of events to categories judged to have the same meaning, compared with 4% for random pairs. TypeSafe Jev provided a second, decision-only assessment of the same transcript contexts. The run on 17 September 2026 used the API alias jev-latest and covered 18,180 events. Category agreement was 23.8%, compared with 5.6% under permutation, across the 17,374 events with labels from both systems (runs/jev_full/summary.json). The alias does not identify an immutable model version, which limits exact replication of the model responses. Prompts and request construction are specified in scripts/jev_pilot.py; the working paths and access arrangements are described in Section S0.

The labels are noisy, and the direction of their bias is unknown. They describe distributions of transcript contexts rather than the meaning of individual facial events. Conditional information estimates are compared with their own permutation references. The 100-draw averaging procedure is repeated within every null replicate, and each draw takes at most one event per connected conversational block. This keeps the scale of the observed statistic and its null comparable.

## S5 Prosody and event sequences

A recurrent prosody encoder was trained with a contrastive objective to match the frozen facial embedding of the same window. Across 512 candidates from other recordings, top-1 retrieval was 4.5%, compared with 0.2% chance. Pitch alone gave 2.5%. Restricting candidates to moments with the partner voiced and the listener silent gave 2.5% among 478 candidates.

Within a recording, top-1 retrieval was 4–5% among 81–90 candidates, compared with 1.1–1.2% chance; top-5 retrieval was 18–22%. Cross-recording retrieval was more successful at matched candidate counts. This indicates that some retrieval performance reflects information shared at recording level rather than precise correspondence between individual moments.

For sequence analysis, consecutive clustered events from one person formed a bigram if separated by less than five seconds. The conditional entropy of the next listener unit was 2.09 bits, compared with $2.91 \pm 0.03$ under within-recording permutations; marginal entropy was 3.48 bits. Same-unit transitions occurred 1,227 times against 823 expected.

The strongest other transition was a downward nod followed by a head raise. However, the energy-based segmenter can split a continuous movement at an intervening minimum, so these counts do not by themselves distinguish a two-part movement from two separate events. Across participants, laughter followed laughter 254 times against 141 expected, the only robust cross-person regularity in this analysis.

## S6 Manual features and event selection

Two preprocessing steps were added when applying the facial architecture to manual movement. Event selection required a substantial wrist excursion, and posture channels were high-pass filtered. Table S7 records the earlier pipeline variants so that their effect can be assessed. The single surrogate run in this table is distinct from the 20-run distributions reported below.

**Table S7**

*Manual partitions under successive preprocessing variants*

Source files: runs/eval/gest_stability/summary.json, runs/eval/gest_stability2/summary.json, runs/eval/gest_stability3/summary.json

| Version | Events | Clusters | Noise share | Surrogate clusters (one draw) |
| --- | --- | --- | --- | --- |
| energy peaks, per-recording normalisation only | 17420 | 16 | 0.62 | 2 |
| all arm motion, no postural high-pass | 40949 | 24 | 0.61 | 2 |
| gestural excursions, postural high-passed (reported) | 12537 | 2 | 0 | 11 |

*Note.* The reported noise share of 0 is rounded; the final partition assigns 12,529 of 12,537 events, leaving eight unassigned.

Of the 40,949 initial arm-energy peaks, 17% brought a wrist above shoulder height. At the median peak, the hands remained 1.19 shoulder widths below the shoulder line. Requiring a wrist to rise at least half a shoulder width above its own four-second running-median resting level retained 12,537 events. This selects excursions, not a linguistically validated set of gestures.

Without posture filtering, the ten posture channels accounted for 62% of the between-cluster variance, compared with 16% for 88 hand-shape channels. Differences in resting position therefore dominated these earlier partitions. Subtracting a four-second running median reduced this source of variation. The facial prototype analysis separately measures change from each window's initial frame.

After both steps, clustering returned two groups of 11,046 and 1,483 events across minimum cluster sizes of 10–80. The covariance-matched surrogate counts were as follows, with 20 runs for each representation.

Full facial sample, 86,477 events: 6, 2, 3, 3, 2, 2, 2, 4, 3, 2, 2, 2, 3, 2, 4, 4, 8, 3, 2, 3. The median was 3, the range 2–8 and the mean $3.1 \pm 1.5$.

Listener facial sample, 30,202 events: 2, 2, 11, 2, 10, 2, 7, 2, 2, 9, 8, 11, 8, 3, 2, 2, 7, 9, 2, 2. The median was 2.5, the range 2–11 and the mean $5.2 \pm 3.5$.

Selected manual sample, 12,537 events: 10, 2, 7, 2, 2, 2, 2, 2, 11, 10, 13, 11, 3, 8, 2, 6, 13, 2, 8, 3. The median was 4.5, the range 2–13 and the mean $6.0 \pm 4.1$.

The observed facial cluster counts exceeded all 20 corresponding surrogate counts, whereas the observed manual count was at the lower end of its reference distribution. This is a pipeline-specific result. It does not establish that manual behaviour lacks categories, and subsequent analyses use only the timing of manual events.

## S6b Alignment statistics and temporal references

### *S6b.1 Head-dominated units*

The head-dominance criterion compared the largest change from the first frame across all channels of a two-second prototype. Head angles were divided by ten, as in the prototype space. A unit qualified when the largest change was in a head-pose channel rather than a blendshape. Twelve units qualified: L3, L10, L11, L12, L15, L16, L18, L19, L23, L24, L25 and L26. They included the gross turns L18 and L19 and the tilt L15.

Excluding these units left 5,753 facial events from 1,438 recordings. Pairing ratios were .98 for own hands, $p = .75$, and 1.29 for partner hands, $p = .0005$. This control removes units dominated by head pose; it does not remove every trace of head movement from the retained signals.

### *S6b.2 Counting and circular shifts*

The main alignment statistic counts a facial event once for a given hand stream if it overlaps at least one gesture. The observed-to-expected ratio divides that count by the mean count from 2,000 null replicates. The $p$ value is $(k + 1)/(B + 1)$, giving a minimum of approximately .0005. The per-unit pairing map, head and gesture-rate controls, and apex-order analysis use the pairing statistic specified in the main text rather than the event-once statistic.

For a circular shift, all gestures in a recording receive the same random temporal offset modulo that recording's actual duration. The duration is not estimated from the first and last gesture. Counts, durations, intergesture intervals and temporal coverage are preserved. A gesture wrapping past the end occupies both the recording's final portion and its initial portion; overlap is tested against their union.

### *S6b.3 Speech-state matching*

The gesturer's voice activity is coded every 0.1 seconds as voiced, silent for less than one second, or silent for at least one second. Each event retains its duration and the speech-state category of its observed onset. Events are placed longest first. Up to 40 candidate onsets are drawn uniformly from matching frames, and the first that avoids previously placed events is accepted. If no candidate is free, the final candidate is retained.

Independent placement can make gestures overlap each other and thereby reduce their combined coverage. The rejection step addresses this problem, while introducing dependence among accepted placements. Table S8 compares coverage in a diagnostic of 500 recordings with 20 draws each.

**Table S8**

*Mean gesture coverage under alternative null placements*

Source file: runs/eval/null_coverage/summary.json

| Placement | Coverage | Relative to observed |
| --- | --- | --- |
| observed | 0.0945 | NA |
| free shift | 0.0945 | +0.00% |
| speech matched independent | 0.0889 | -5.95% |
| speech matched with rejection | 0.0945 | -0.00% |
| (placements that exhausted all 40 candidates) | | 0.01% |

*Note.* Coverage is the fraction of a recording occupied by at least one manual event. The final row describes placement failures, not coverage. The displayed −0.00% reflects rounding of a very small negative difference.

Independent speech-matched placement reduced mean coverage by 5.95%. With rejection, mean coverage was within 0.01% of the observed value, and 0.01% of placements exhausted all candidates. This is an empirical diagnostic, not a guarantee of exact coverage preservation for every recording. The speech-matched null retains event count, durations and the coarse state distribution of onsets, but does not preserve intergesture spacing. Circular shifting preserves spacing without conditioning on speech state, so the two references address different sources of alignment.

### *S6b.4 Ratio differences and uncertainty*

For each recording, expected counts are averaged over the same 2,000 null replicates used for the reported ratios and p values. The difference of ratios is the partner ratio minus the own ratio, calculated before rounding. It is not estimated from a separate set of random draws.

For each of 5,000 bootstrap replicates, connected participant blocks are sampled with replacement. People linked through shared sessions are resampled together. Within that replicate, the statistic is the summed observed partner count divided by its summed expected count, minus the corresponding own-hand ratio. The 2.5th and 97.5th percentiles give the interval. Block resampling is used here for ratios; it is not used in the conditional mutual-information analysis.

**Table S9**

*Alignment ratios and block-bootstrap intervals in both samples*

Source runs: runs/eval/alignment_controls_v4, runs/eval/alignment_heldout_v2

| Sample | Null | Facial events | Own | Partner | Ratio difference | 95% interval | Blocks |
|---|---|---|---|---|---|---|---|
| discovery | free shift | 8303 | 0.891 | 1.219 | 0.328 | 0.231 to 0.415 | 302 |
| discovery | speech-matched | 8303 | 0.963 | 1.144 | 0.182 | 0.098 to 0.267 | 302 |
| held out | free shift | 3544 | 0.868 | 1.305 | 0.437 | 0.314 to 0.564 | 147 |
| held out | speech-matched | 3544 | 0.935 | 1.249 | 0.314 | 0.209 to 0.424 | 147 |

*Note.* Values retain three-decimal precision from the supplied summaries. Differences are calculated from unrounded ratios, so subtraction of displayed values may differ in the last digit. The scripts are scripts/alignment_controls.py and scripts/null_coverage.py.

## S7 Observer pilot

### *S7.1 Procedure and retained responses*

The application presented silent clips without transcripts. Raters first described individual clips and could mark them uninterpretable. Repeated clips served as catch trials. They then judged clip pairs as having the same or different communicative function, with an unclear option. Pairs were drawn from the same or different inventory units and from corresponding random-embedding groups. Each of the four cells contained 30 pairs, and all completers saw the same 120 pairs.

Eight volunteers began and six completed both stages. The six completers were aged 20–25 and had been approached directly by the author. They had no other role in the research and had not seen the inventory or been told the tested contrast. This was a convenience sample, with no population sampling frame. Only completers entered the reported analyses.

Stage 2 recorded 721 submissions, of which 720 were unique after one exact duplicate was removed. Thirty-eight responses were unclear, leaving 682 judgements. Unclear counts were 7 for inventory within-unit pairs, 13 for inventory between-unit pairs, and 9 for each control condition. The resulting denominators were 173, 167, 171 and 171. Three raters used the option on 14%, 15% and 2% of trials; three did not use it.

Intervals were bootstrapped over distinct pairs to account for repeated judgements of the same stimuli. Agreement coefficients used the 86 pairs with valid same/different responses from all six raters. Thirty further pairs had responses from five raters and four had responses from four.

**Table S10**

*Pair judgements by inventory and pair type*

Source file: runs/eval/study_pairs_r6/summary.json

| Inventory | Pair type | Same | n | Rate | 95% interval |
| --- | --- | --- | --- | --- | --- |
| model | between | 40 | 167 | 0.24 | 0.18–0.31 |
| model | within | 97 | 173 | 0.561 | 0.49–0.63 |
| random | between | 50 | 171 | 0.292 | 0.23–0.36 |
| random | within | 43 | 171 | 0.251 | 0.19–0.32 |

**Table S11**

*Individual rater results for inventory pairs*

Source file: runs/eval/study_pairs_r6/per_rater.csv

| Rater | Within | Between | Difference | Within n | Between n |
| --- | --- | --- | --- | --- | --- |
| R1 | 0.667 | 0.233 | 0.433 | 30 | 30 |
| R2 | 0.704 | 0.348 | 0.356 | 27 | 23 |
| R3 | 0.483 | 0.172 | 0.31 | 29 | 29 |
| R4 | 0.633 | 0.333 | 0.3 | 30 | 30 |
| R5 | 0.467 | 0.2 | 0.267 | 30 | 30 |
| R6 | 0.407 | 0.16 | 0.247 | 27 | 25 |

**Table S12**

*Sensitivity to leaving out each rater*

Source file: runs/eval/study_pairs_r6/leave_one_out.csv

| Dropped | Inventory difference | Control difference | Interaction |
| --- | --- | --- | --- |
| none | 0.321 | -0.041 | 0.362 |
| R3 | 0.323 | -0.019 | 0.342 |
| R4 | 0.326 | -0.057 | 0.383 |
| R2 | 0.312 | -0.042 | 0.354 |
| R5 | 0.332 | -0.057 | 0.389 |
| R6 | 0.336 | -0.035 | 0.371 |
| R1 | 0.298 | -0.035 | 0.333 |

**Table S13**

*Agreement across complete stimulus pairs*

Source file: runs/eval/rater_icc_r6/summary.json

| Set | Pairs | ICC(2,1) | 95% interval | ICC(2,k) |
| --- | --- | --- | --- | --- |
| all | 86 | 0.31 | 0.21–0.40 | 0.729 |
| inventory | 42 | 0.369 | 0.24–0.49 | 0.778 |
| Random embedding | 44 | 0.209 | 0.07–0.35 | 0.613 |

*Note.* ICC(2,1) is the two-way random-effects single-rater coefficient; ICC(2,k) is the corresponding mean-rater coefficient. Rater labels are presentation identifiers, not study tokens.

### *S7.2 Scoring the written descriptions*

The same locally run model produced both description scores. The instruments therefore assess different aspects of the descriptions using one model, rather than providing independent judges. The pairwise instrument compared two descriptions on a ten-point similarity scale, with randomised text order and identical-text calibration pairs. A blind manual rescore of 260 pairs correlated with the model scores at Spearman's rho = .85.

**Table S14**

*Pairwise similarity of written descriptions*

Source file: runs/eval/rater_pair_similarity_r6/summary.json

| Comparison | Pairs | Mean of 10 | 95% interval | Median | Share ≥ 7 |
| --- | --- | --- | --- | --- | --- |
| Different units | 300 | 2.93 | 2.70–3.17 | 2 | 10% |
| Identical text | 40 | 10 | 10.00–10.00 | 10 | 100% |
| Same clip | 1311 | 4.38 | 4.24–4.53 | 4 | 25% |
| Same clip, control | 195 | 4.71 | 4.32–5.11 | 4 | 33% |
| Same unit, different clip | 300 | 3.4 | 3.15–3.66 | 3 | 12% |

The collective instrument read all descriptions of a clip together, in shuffled order and without the unit label. It used four categories scored 0–3: unrelated or contradictory, sharing only a general direction, compatible aspects of the same moment, and a shared reading. Eligible clips required at least four raters. Table S15 gives the results for the six-rater analysis.

**Table S15**

*Collective assessment of descriptions of the same clip*

Source file: runs/eval/rater_collective_r6_gemma/summary.json

| Set | Clips | Mean | 95% interval | Same reading | Compatible | Direction only | Unrelated |
|---|---|---|---|---|---|---|---|
| inventory | 110 | 1.64 | 1.51–1.76 | 6% | 57% | 30% | 6% |
| Random embedding | 17 | 1.53 | 1.18–1.82 | 6% | 47% | 41% | 6% |
| all | 127 | 1.62 | 1.50–1.75 | 6% | 56% | 31% | 6% |

*Note.* Percentages are rounded independently and need not sum to 100. Mean scores use the 0–3 scale.

These collective scores cannot be compared directly with earlier versions. The judging model, rater set and eligible clip set changed together between the five- and six-rater analyses. The proportion assigned a shared reading is also sensitive to the distinction between identical interpretations and compatible aspects. The main text therefore emphasises the pairwise ordering and the limited frequency of complete convergence, rather than treating a particular percentage as a stable population estimate.

The Declarations section in the main article contains the full account of consent, recruitment and the absence of institutional ethics review or exemption. This pilot is reported as a feasibility study. A larger recruited study has not been conducted.